\documentclass[aps,pra,twocolumn,superscriptaddress,nofootinbib,floatfix]{revtex4-2}
\usepackage{amsmath,amssymb,graphicx}
\usepackage{xcolor}
\usepackage[colorlinks=true,linkcolor=blue,citecolor=blue,urlcolor=blue]{hyperref}
\newcommand{\ii}{\mathrm{i}}
\newcommand{\dd}{\mathrm{d}}
\newcommand{\Tr}{\operatorname{Tr}}
\newcommand{\Nop}{\hat{N}}
\newcommand{\Hm}{\mathcal{H}}
\newcommand{\cL}{\mathcal{L}}
\newcommand{\cS}{\mathcal{S}}
\newcommand{\Cf}{\mathcal{C}}
\newcommand{\Pp}{\mathcal{P}}
\begin{document}

\title{Quantum jumps, excitation capacity, and the order of interference photon blockade}

\author{M.~Y. Abd-Rabbou}
\email[Contact author: ]{m.elmalky@azhar.edu.eg}
\affiliation{School of Physics, University of Chinese Academy of Sciences, Yuquan Road 19A, Beijing 100049, China}
\affiliation{Mathematics Department, Faculty of Science, Al-Azhar University, Nasr City 11884, Cairo, Egypt}

\author{Cong-Feng Qiao}
\email[Contact author: ]{qiaocf@ucas.ac.cn}
\affiliation{School of Physics, University of Chinese Academy of Sciences, Yuquan Road 19A, Beijing 100049, China}
\affiliation{International Centre for Theoretical Physics Asia-Pacific, UCAS, Beijing 100190, China}

\begin{abstract}
Interference photon blockade turns a resonator with weak nonlinearity into a single-photon source. Its operating points are found from a truncated pure state that neglects quantum jumps. We solve the master equation of a cavity coupled to a general matter system order by order in a weak drive and block by block in the excitation number. The amplitude for emitting a given number of photons is a polynomial in the complex ratio of the two drives, which fixes the number of operating points. When the coupling conserves the excitation number, the matter drive adds one excitation, and every loss removes one, the order of the blockade, the power of the photon number in the pair correlation, cannot exceed the number of excitations the matter can hold. A two-level emitter therefore gives first-order blockade at best. Pure dephasing breaks these conditions and sets a floor below which the correlation cannot fall. The prefactor of the correlation contains a two-photon population created by quantum jumps, which every truncated pure state misses. We give this population as a time integral over the relaxation that follows a jump. For a cavity with one emitter, it carries most of the residual correlation at most of the tested operating points. In an anharmonic three-level ladder, the truncated pure state predicts second-order blockade on a family of operating points, while the jumps keep the order at one.
\end{abstract}

\maketitle

\section{Introduction}

Photon blockade suppresses the emission of photon pairs by a resonator under weak drive and turns the resonator into a single-photon source. In the conventional mechanism, a large anharmonicity of the energy spectrum detunes the two-photon transition~\cite{Birnbaum2005,Faraon2008}. In the interference mechanism, two excitation pathways to the two-photon state cancel each other, so a weak nonlinearity suffices~\cite{Liew2010,Bamba2011}. Interference blockade has been observed in the optical~\cite{Snijders2018} and microwave~\cite{Vaneph2018} domains. A quantum dot in a microcavity has produced strong antibunching in reflection, attributed to the saturation of the dot and to the interference of the reflected drive with the incoherent light scattered by the dot~\cite{Wang2025}. The emitter rather than the resonator has also been driven in cavity quantum electrodynamics~\cite{Hamsen2017}. Driving two parts of the system with separate fields turns the cancellation into a condition on the complex ratio of the two drives. This scheme was proposed for a quantum dot in a cavity~\cite{Tang2015} and for coupled Kerr cavities~\cite{Xu2014,Shen2015,Wang2017}, and it has since been applied to an emitter in the weak-coupling regime~\cite{Noh2020}, to emitters coupled by two-photon exchange~\cite{Zhou2025,Chang2026}, and to a Kerr dimer~\cite{Ohadi2026}.

The operating points of these schemes are found from a truncated pure state. The density matrix is replaced by a wave function restricted to one or two excitations, and its evolution is generated by a non-Hermitian Hamiltonian that keeps the decay but drops the quantum jumps. The weak-excitation limit of cavity quantum electrodynamics supports this description at leading order~\cite{Carmichael1991}. For a class of systems, the whole master-equation evolution follows from the jump-free evolution~\cite{Visser1995}. Recent work drops the jump terms because the states that feed them have small populations~\cite{Zhao2026,Ohadi2026}. The residual correlation at an operating point, where the two-photon amplitude cancels, has been computed model by model. For coupled Kerr modes at the optimal condition, the pair correlation grows in proportion to the photon number, and the residual has been attributed to states beyond the truncation and to mixedness~\cite{Flayac2017}. The same work finds this linear law for a cavity with an undriven emitter. In other models, the residual correlation is estimated in closed form from a truncated pure state and compared with the full master equation~\cite{Chang2026,Cui2026}. A jump has been found to populate a state that the non-Hermitian treatment leaves empty, for an emitter-driven two-photon coupling and for a three-body interaction~\cite{Dong2026,Zhao2026}. Treated as a perturbation, the jumps weaken a loss-induced blockade~\cite{Yin2026}. A cancellation that targets one photon number leaves the others unsuppressed~\cite{Zubizarreta2020}, and at intermediate drive an ensemble of emitters cancels the response of a driven cavity only up to the number of emitters~\cite{Karmstrand2023}. The operating points themselves are derived for each model from truncated amplitude equations, although for two Kerr modes the cancellation condition is already a quadratic in the complex drive ratio~\cite{Shen2015,Wang2017}, and for a cavity with a driven emitter it is solved in closed form~\cite{Flayac2017}. These results leave open a general rule for the operating points, a bound on how fast the pair correlation can vanish, an exact expression for the residual correlation, and a criterion for when the truncated pure state fails.

We expand the steady state of a cavity coupled to a general matter system in powers of the drive amplitude and split each order into blocks of fixed excitation number. The highest blocks at each order form a pure state, and this pure state is the part of the weak-excitation description that is exact. The amplitude for emitting a given number of photons follows as a polynomial in the ratio of the two drives. The number of operating points is therefore known, and they lie in an annulus computed from a few evaluations of the amplitude. When the matter drive adds one excitation and every loss removes one, the order of the blockade, defined by the power of the photon number in the pair correlation, is limited by the number of excitations the matter can hold. The prefactor of the correlation contains a two-photon population that the jumps create after each emission. We give it as a time integral over the relaxation that follows a jump. An anharmonic three-level ladder provides a family of operating points on which this population is the whole residual, and on which the truncated pure state predicts a faster blockade than the system shows.

The paper is organized as follows. Section~\ref{sec:model} introduces the model and the weak-drive expansion and derives the purity of the leading blocks. Section~\ref{sec:poly} treats the photon amplitudes as polynomials in the drive ratio and locates their roots. Section~\ref{sec:order} defines the order of the blockade, bounds it by the excitation capacity of the matter, and gives the dependence of the correlation on the delay. Section~\ref{sec:residual} derives the jump-created population, compares the exact prefactor with the pure-state value, and states the conditions for an experiment. Section~\ref{sec:ladder} studies the three-level ladder. Section~\ref{sec:related} compares the results with earlier treatments, and Sec.~\ref{sec:conclusion} concludes.

\section{Model and weak-drive expansion}\label{sec:model}

A cavity mode with annihilation operator $\hat{a}$ couples with strength $g$ to a two-level emitter with lowering operator $\hat{\sigma}^{-}$. The cavity and the emitter are detuned by $\Delta_{c}$ and $\Delta_{a}$ from a common drive. In the frame rotating at the drive frequency, with $\hbar=1$, the Hamiltonian is $\hat{H}=\hat{H}_{\rm sys}+E\hat{X}(z)$ with
\begin{align}
\hat{H}_{\rm sys}&=\Delta_{c}\hat{a}^{\dagger}\hat{a}+\Delta_{a}\hat{\sigma}^{+}\hat{\sigma}^{-}
 +g\left(\hat{a}^{\dagger}\hat{\sigma}^{-}+\hat{\sigma}^{+}\hat{a}\right) ,
\label{eq:H0}\\
\hat{X}(z)&=\hat{a}+\hat{a}^{\dagger}+z\hat{\sigma}^{+}+\bar z\hat{\sigma}^{-} .
\label{eq:X}
\end{align}
Here $E$ is the real amplitude of the cavity drive, and the complex number $z$ is the ratio of the emitter drive to the cavity drive, including their relative phase. Both drive terms derive from one coherent source. The cavity decays at rate $\kappa$ and the emitter at rate $\gamma$, and the density matrix $\hat{\rho}$ obeys
\begin{align}
\frac{\dd\hat{\rho}}{\dd t}={}&-\ii\left[\hat{H},\hat{\rho}\right]
+\frac{\kappa}{2}\left(2\hat{a}\hat{\rho}\hat{a}^{\dagger}-\hat{a}^{\dagger}\hat{a}\hat{\rho}-\hat{\rho}\hat{a}^{\dagger}\hat{a}\right)\nonumber\\
&+\frac{\gamma}{2}\left(2\hat{\sigma}^{-}\hat{\rho}\hat{\sigma}^{+}-\hat{\sigma}^{+}\hat{\sigma}^{-}\hat{\rho}-\hat{\rho}\hat{\sigma}^{+}\hat{\sigma}^{-}\right) .
\label{eq:master}
\end{align}
We take $\kappa=1$ as the unit of frequency and write $\tilde\Delta_{c}=\Delta_{c}-\ii\kappa/2$ and $\tilde\Delta_{a}=\Delta_{a}-\ii\gamma/2$. The right side of Eq.~\eqref{eq:master} at $E=0$ defines the undriven Liouvillian $\cL_{0}$.

The Hamiltonian $\hat{H}_{\rm sys}$ conserves the excitation number $\Nop=\hat{a}^{\dagger}\hat{a}+\hat{\sigma}^{+}\hat{\sigma}^{-}$. Let $\Hm_{m}$ be the eigenspace of $\Nop$ with eigenvalue $m$, $\hat{P}_{m}$ the projector onto it, and $|n,s\rangle$ the state with $n$ photons and $s\in\{0,1\}$ emitter excitations. The jump operators $\hat{L}_{1}=\hat{a}$ and $\hat{L}_{2}=\hat{\sigma}^{-}$, with rates $\Gamma_{1}=\kappa$ and $\Gamma_{2}=\gamma$, lower $\Nop$ by one. Pure dephasing of the emitter conserves $\Nop$ and so is not among these jumps. Between jumps, the evolution is generated by the non-Hermitian Hamiltonian
\begin{equation}
\hat{H}_{\rm eff}=\hat{H}_{\rm sys}-\frac{\ii}{2}\sum_{\mu}\Gamma_{\mu}\hat{L}_{\mu}^{\dagger}\hat{L}_{\mu}
=\hat{H}_{\rm sys}-\frac{\ii\kappa}{2}\hat{a}^{\dagger}\hat{a}-\frac{\ii\gamma}{2}\hat{\sigma}^{+}\hat{\sigma}^{-} ,
\label{eq:Heff}
\end{equation}
which also conserves $\Nop$. We write $\hat{H}_{m}$ for its restriction to $\Hm_{m}$. The drive operator splits as $\hat{X}=\hat{V}+\hat{V}^{\dagger}$, with the raising part $\hat{V}=\hat{a}^{\dagger}+z\hat{\sigma}^{+}$. We call the emitter drive the control. Its raising part $z\hat{\sigma}^{+}$ raises $\Nop$ by one, and we say that the control has charge one.

We assume complete decay, by which we mean that every jump lowers $\Nop$ and that no eigenvector of $\hat{H}_{\rm sys}$ in $\Hm_{m}$ with $m\ge1$ is annihilated by every $\hat{L}_{\mu}$. For a normalized eigenvector $|\varepsilon\rangle\in\Hm_{m}$ of $\hat{H}_{m}$ with eigenvalue $\varepsilon$, Eq.~\eqref{eq:Heff} gives
\begin{equation}
\operatorname{Im}\varepsilon=-\frac{1}{2}\sum_{\mu}\Gamma_{\mu}\bigl\|\hat{L}_{\mu}|\varepsilon\rangle\bigr\|^{2} .
\label{eq:Imeps}
\end{equation}
A zero value would require every $\hat{L}_{\mu}$ to annihilate $|\varepsilon\rangle$, which would then be an eigenvector of $\hat{H}_{\rm sys}$. Complete decay therefore gives $\operatorname{Im}\varepsilon<0$ for every eigenvalue of $\hat{H}_{m}$ with $m\ge1$, and the undriven steady state is the vacuum $|0\rangle\equiv|0,0\rangle$. Only these properties enter the derivations, which therefore hold for any matter system with a unique state of zero excitation, with $\hat{\sigma}^{+}$ replaced by the matter raising operator that the control contains and with any set of jumps that lower $\Nop$ by one.

For small real $E$, the steady state has the asymptotic expansion $\hat{\rho}_{\rm ss}=\sum_{k\ge0}E^{k}\hat{\rho}^{(k)}$. Inserting it into Eq.~\eqref{eq:master} and collecting powers of $E$ gives
\begin{equation}
\cL_{0}\hat{\rho}^{(k)}=\ii\left[\hat{X},\hat{\rho}^{(k-1)}\right] ,\qquad
\hat{\rho}^{(0)}=|0\rangle\langle0| ,
\label{eq:recursion}
\end{equation}
for $k\ge1$, with the normalization condition $\Tr\hat{\rho}^{(k)}=0$. To solve Eq.~\eqref{eq:recursion}, write $\hat{Y}_{mm'}=\hat{P}_{m}\hat{Y}\hat{P}_{m'}$ for the blocks of an operator $\hat{Y}$. Since $\hat{H}_{\rm eff}$ conserves $\Nop$ and each jump lowers it by one, the undriven Liouvillian acts on blocks as
\begin{equation}
(\cL_{0}\hat{Y})_{mm'}=\cS_{mm'}(\hat{Y}_{mm'})+\sum_{\mu}\Gamma_{\mu}\hat{L}_{\mu}\hat{Y}_{m+1,m'+1}\hat{L}_{\mu}^{\dagger} ,
\label{eq:blocks}
\end{equation}
with $\cS_{mm'}(\hat{Y})=-\ii(\hat{H}_{m}\hat{Y}-\hat{Y}\hat{H}_{m'}^{\dagger})$. The eigenvalues of $\cS_{mm'}$ are $-\ii(\varepsilon-\bar\varepsilon')$, with $\varepsilon$ an eigenvalue of $\hat{H}_{m}$ and $\varepsilon'$ one of $\hat{H}_{m'}$. The real part of each is $\operatorname{Im}\varepsilon+\operatorname{Im}\varepsilon'$, which is negative unless $m=m'=0$, so $\cS_{mm'}$ is invertible for $(m,m')\neq(0,0)$.

The commutator in Eq.~\eqref{eq:recursion} moves a block by one step in $m$ or in $m'$. By induction on $k$, $\hat{\rho}^{(k)}$ has nonzero blocks only for $m+m'\le k$ with $k-m-m'$ even. Equation~\eqref{eq:blocks} is then solved from the top down. The blocks with $m+m'=k$ come first, the lower blocks follow with the jump term as a known source, and the vacuum block $\hat{\rho}^{(k)}_{00}$ is fixed by the normalization. The solution is unique. In a nonzero element of the kernel of $\cL_{0}$, the nonzero block of largest $m+m'$ receives no jump term, so $\cS_{mm'}$ must annihilate it. This is possible only for $(m,m')=(0,0)$, and the kernel is spanned by $|0\rangle\langle0|$, which the normalization condition removes.

The blocks with $m+m'=k$ are the highest present at order $k$, and we call them the leading blocks. Define the amplitudes
\begin{equation}
\phi_{0}=|0\rangle ,\qquad \phi_{m}=-\hat{H}_{m}^{-1}\hat{P}_{m}\hat{V}\phi_{m-1} ,
\label{eq:phi}
\end{equation}
which are the stationary amplitudes of the non-Hermitian Hamiltonian $\hat{H}_{\rm eff}+E\hat{V}$, order by order in $E$. The leading blocks are pure,
\begin{equation}
\hat{\rho}^{(m+m')}_{mm'}=\phi_{m}\phi_{m'}^{\dagger} ,
\label{eq:pure}
\end{equation}
for all $m,m'\ge0$. To derive Eq.~\eqref{eq:pure}, take $m+m'=k$. The jump term in Eq.~\eqref{eq:blocks} contains $\hat{\rho}^{(k)}_{m+1,m'+1}$, which vanishes because its index sum exceeds $k$. The commutator supplies only blocks of order $k-1$ with index sum $k-1$, and Eq.~\eqref{eq:recursion} becomes
\begin{equation}
\cS_{mm'}\bigl(\hat{\rho}^{(k)}_{mm'}\bigr)=\ii \hat{V}\hat{\rho}^{(k-1)}_{m-1,m'}-\ii\hat{\rho}^{(k-1)}_{m,m'-1}\hat{V}^{\dagger} ,
\label{eq:leading}
\end{equation}
where terms with index $-1$ are absent. Assume that $\hat{\rho}^{(k-1)}_{m-1,m'}=\phi_{m-1}\phi_{m'}^{\dagger}$ and $\hat{\rho}^{(k-1)}_{m,m'-1}=\phi_{m}\phi_{m'-1}^{\dagger}$. By Eq.~\eqref{eq:phi}, $\hat{H}_{m}\phi_{m}=-\hat{P}_{m}\hat{V}\phi_{m-1}$, and therefore $\cS_{mm'}(\phi_{m}\phi_{m'}^{\dagger})=\ii\hat{V}\phi_{m-1}\phi_{m'}^{\dagger}-\ii\phi_{m}\phi_{m'-1}^{\dagger}\hat{V}^{\dagger}$, which is the right side of Eq.~\eqref{eq:leading}. Since $\cS_{mm'}$ is invertible, $\hat{\rho}^{(k)}_{mm'}=\phi_{m}\phi_{m'}^{\dagger}$. The induction starts from $\hat{\rho}^{(0)}=\phi_{0}\phi_{0}^{\dagger}$.

Equation~\eqref{eq:pure}, which we call block purity, is the exact, block-by-block form of the weak-excitation pure-state description~\cite{Carmichael1991,Visser1995}, on which the truncated-amplitude method for blockade conditions rests. No jump reaches a leading block, because a jump maps the block $(m+1,m'+1)$ to $(m,m')$ at the same order. Block purity says nothing about the blocks below the leading ones, which are the blocks that the jumps feed.

In the Lindblad calculation used for the numerical checks, Eq.~\eqref{eq:recursion} is solved as a linear system for the vectorized density matrix in a Fock space truncated at a fixed photon number, with one row of $\cL_{0}$ replaced by the trace condition. One factorization of this modified $\cL_{0}$ serves all orders and all values of $z$, because $z$ enters only the source term.

\section{Photon amplitudes as polynomials in the drive ratio}\label{sec:poly}

Interference blockade is designed by canceling the two-photon amplitude, so the dependence of the photon amplitudes on the drive ratio determines the number and the location of the operating points.

Define the $n$-photon amplitude
\begin{equation}
C_{n}(z)=\Tr\bigl[\hat{a}^{n}\hat{\rho}^{(n)}\bigr] .
\label{eq:Cn}
\end{equation}
The operator $\hat{a}^{n}$ lowers $\Nop$ by $n$, and $\hat{\rho}^{(n)}$ has no block with $m+m'>n$. Only the block $(n,0)$ contributes, and block purity gives $C_{n}=\langle0|\hat{a}^{n}\phi_{n}\rangle$. For the charge-one control of Eq.~\eqref{eq:X}, each step of Eq.~\eqref{eq:phi} applies $\hat{V}=\hat{a}^{\dagger}+z\hat{\sigma}^{+}$, which contains $z$ and not $\bar z$. After $n$ steps, $C_{n}$ is a polynomial of degree at most $n$ in $z$.

The same holds for a control of any charge that enters at the matching order of the drive. Let the control enter the Hamiltonian as $E^{q}(z\hat{Q}^{\dagger}+\bar z\hat{Q})$, with $[\Nop,\hat{Q}^{\dagger}]=q\hat{Q}^{\dagger}$ and $q\ge1$ an integer, while the cavity drive enters as $E(\hat{a}+\hat{a}^{\dagger})$. The commutator of this control with $\hat{\rho}^{(k-q)}$ contributes four terms at order $k$. On the leading blocks, where $m+m'=k$, two of them, $\bar z\hat{Q}\hat{\rho}^{(k-q)}_{m+q,m'}$ and $\hat{\rho}^{(k-q)}_{m,m'+q}z\hat{Q}^{\dagger}$, refer to blocks of index sum $k+q$, which are absent at order $k-q$. The remaining $\bar z$ term, $\hat{\rho}^{(k-q)}_{m,m'-q}\bar z\hat{Q}$, stands on the right of the density matrix and needs $m'\ge q$, so it does not reach the block $(n,0)$ that carries $C_{n}$. Since $z\hat{Q}^{\dagger}$ raises the index sum by $q$ at order $E^{q}$, and every other term raises it by at most one per order, every block keeps $m+m'\le k$ at order $k$. A jump that lowers $\Nop$ by $r\ge1$ maps the block $(m+r,m'+r)$, of index sum $k+2r$, into $(m,m')$, so no jump reaches a leading block whatever $r$ is. The derivation of Eq.~\eqref{eq:pure} then holds with
\begin{equation}
\phi_{m}=-\hat{H}_{m}^{-1}\hat{P}_{m}\bigl(\hat{a}^{\dagger}\phi_{m-1}+z\hat{Q}^{\dagger}\phi_{m-q}\bigr) ,
\label{eq:phiq}
\end{equation}
where $\phi_{m}=0$ for $m<0$. For $q\ge2$, $z$ carries the dimension of a frequency to the power $1-q$. Each use of $\hat{Q}^{\dagger}$ raises $\Nop$ by $q$ and contributes one factor of $z$, so the steps from $\phi_{0}$ to $\phi_{n}$ use the control at most $\lfloor n/q\rfloor$ times. Hence
\begin{equation}
C_{n}(z)=\sum_{l=0}^{\lfloor n/q\rfloor}\beta_{l}z^{l} ,\qquad
\partial_{\bar z}C_{n}=0 ,
\label{eq:main}
\end{equation}
with coefficients $\beta_{l}$ that depend on $n$, on the detunings, the couplings, and the loss rates, but not on $z$.

Equation~\eqref{eq:main} also follows from a count of drive insertions, without block purity. Iterating Eq.~\eqref{eq:recursion} writes $\hat{\rho}^{(n)}$ as a sum of terms. Each term is a sequence of drive insertions on the ket or on the bra, separated by the inverse of $\cL_{0}$. Let a term contain $d_{+}$ insertions of $z\hat{Q}^{\dagger}$, $d_{-}$ of $\bar z\hat{Q}$, $h_{+}$ of $\hat{a}^{\dagger}$, and $h_{-}$ of $\hat{a}$. On either side of the density matrix, $\hat{a}^{\dagger}$ and $z\hat{Q}^{\dagger}$ increase the difference $m-m'$ of the block indices by one and by $q$, and $\hat{a}$ and $\bar z\hat{Q}$ decrease it. The map $\cL_{0}$ conserves this difference, because $\hat{H}_{\rm eff}$ conserves $\Nop$ and a jump lowers both indices by the same amount. On the bra side, this holds because, for a block $|\xi\rangle\langle\xi'|$, the product $|\xi\rangle\langle\xi'|\hat{a}^{\dagger}=|\xi\rangle\langle\hat{a}\xi'|$ lowers the bra index, while multiplication by $\hat{a}$ from the right raises it. The trace with $\hat{a}^{n}$ selects $m-m'=n$. Counting powers of $E$ and the change of $m-m'$ gives
\begin{equation}
q(d_{+}+d_{-})+h_{+}+h_{-}=n ,\qquad q(d_{+}-d_{-})+h_{+}-h_{-}=n .
\label{eq:count}
\end{equation}
Subtracting the two relations gives $qd_{-}+h_{-}=0$. Since no count is negative, $d_{-}=h_{-}=0$ and $d_{+}\le\lfloor n/q\rfloor$. Every term carries $z^{d_{+}}$ and no $\bar z$.

The control must enter at the order that matches its charge. If a control of charge $q$ enters at order $E$ instead, the first relation of Eq.~\eqref{eq:count} loses its factor $q$, $d_{+}+d_{-}+h_{+}+h_{-}=n$, and the difference of the two relations becomes $(q-1)d_{+}=(q+1)d_{-}+2h_{-}$. For $q=2$, this gives $d_{+}=3d_{-}+2h_{-}$ and $h_{+}=n-4d_{-}-3h_{-}\ge0$. At $n=2$, the only solution is $d_{\pm}=h_{-}=0$, so $C_{2}$ does not depend on $z$. At $n=3$, the solutions are $(d_{+},d_{-},h_{-})=(0,0,0)$ and $(2,0,1)$, so $C_{3}=\beta_{0}+\beta_{2}z^{2}$. At $n=4$, the solution $(3,1,0)$ carries $z^{3}\bar z$, so $C_{4}$ depends on $\bar z$ and is not a polynomial in $z$. Such a control also creates blocks with $m+m'>k$, outside the structure derived in Sec.~\ref{sec:model}.

Unless stated otherwise, numerical examples use $\Delta_{c}=1$, $\Delta_{a}=-1.0392$, $g=2$, and $\gamma=0.1$, in units of $\kappa$. For these values, the drive frequency lies between the two polaritons of the cavity and emitter, about $2.2\kappa$ from each. We test the predictions above with the charge-two control $\hat{Q}^{\dagger}=\hat{a}^{\dagger}\hat{\sigma}^{+}$ entering at order $E$. A fit in $z$ finds that $C_{2}$ does not depend on $z$ and that $C_{3}$ has no odd terms, to machine precision, as the count requires. A fit of degree two reproduces $C_{3}$ at a fresh value of $z$ to machine precision, while a fit of degree one misses it with a relative error of order one. The dependence on $\bar z$ is measured by the Wirtinger ratio
\begin{equation}
\frac{|\partial_{\bar z}C_{n}|}{|\partial_{z}C_{n}|} ,\qquad
\partial_{z,\bar z}=\tfrac{1}{2}\left(\partial_{\operatorname{Re}z}\mp\ii\partial_{\operatorname{Im}z}\right) ,
\label{eq:wirtinger}
\end{equation}
with the derivatives taken by central differences of step $10^{-5}$ at $z=0.6+0.3\ii$. For the mismatched control, the ratio is below $10^{-9}$ at $n=3$. At $n=4$ it is $0.14$, independent of the step to five digits for steps from $10^{-3}$ to $10^{-5}$, so $C_{4}$ depends on $\bar z$. For the charge-one control of Eq.~\eqref{eq:X}, the ratio stays below $10^{-9}$ up to $n=4$. These small values are bounds set by the truncation error of the finite differences and by rounding. An emitter coupled to the cavity by two-photon exchange, with the coupling of Eq.~\eqref{eq:H0} replaced by $g(\hat{a}^{\dagger2}\hat{\sigma}^{-}+\hat{\sigma}^{+}\hat{a}^{2})$, has the excitation number $\Nop=\hat{a}^{\dagger}\hat{a}+2\hat{\sigma}^{+}\hat{\sigma}^{-}$, and its emitter drive $E^{2}(z\hat{\sigma}^{+}+\bar z\hat{\sigma}^{-})$ is an order-matched control of charge two. At $\Delta_{c}=0.3$, $\Delta_{a}=0.8$, $g=1.2$, and $\gamma=0.7$, a fit of the predicted degree $\lfloor n/2\rfloor$ reproduces fresh evaluations at machine precision for $n=2,\dots,5$. A fit of one degree less misses them by relative errors of order one, and the ratio of Eq.~\eqref{eq:wirtinger} stays below $2\times10^{-11}$.

For $q=1$ and $\beta_{n}\ne0$, the polynomial of Eq.~\eqref{eq:main} has $n$ roots $z_{j}$, counted with multiplicity. At each of them, the $n$-photon amplitude vanishes at order $E^{n}$. Because $C_{n}$ is holomorphic, its phase winds by $2\pi$ times the multiplicity around each root, and the winding number on a circle that encloses every root is $n$. Cauchy's bound places every root in the annulus $r_{n}\le|z_{j}|\le R_{n}$~\cite{Marden1966,Rahman2002}, where $R_{n}$ and $r_{n}$ are the unique positive solutions of
\begin{equation}
|\beta_{n}|R_{n}^{n}=\sum_{l<n}|\beta_{l}|R_{n}^{l} ,\qquad
|\beta_{0}|=\sum_{l>0}|\beta_{l}|r_{n}^{l} .
\label{eq:cauchy}
\end{equation}
The lower bound requires $\beta_{0}\neq0$ and some $\beta_{l}\neq0$ with $l>0$, and the upper bound some $\beta_{l}\neq0$ with $l<n$. Evaluating $C_{n}$ at $n+1$ values of $z$ on a circle gives the $\beta_{l}$ by a discrete Fourier transform. At fixed detunings, coupling, and loss rates, the roots and the annulus therefore cost $n+1$ evaluations of $\phi_{n}$, whatever the range of control values searched. The annulus bounds the ratio of the emitter drive to the cavity drive that an operating point can require.

\begin{figure}[t]
\includegraphics[width=\columnwidth]{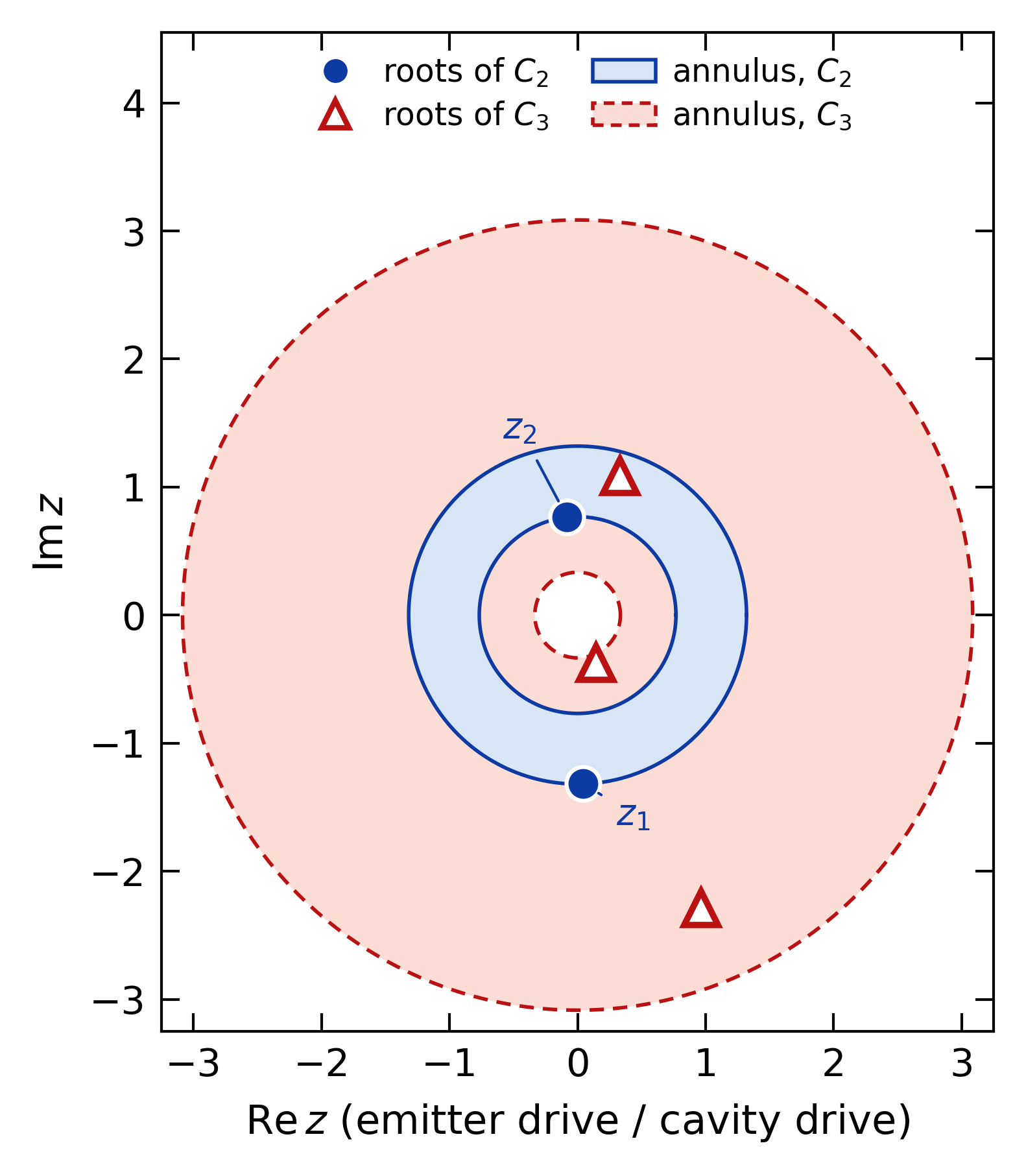}
\caption{\label{fig:roots}Roots of the two-photon amplitude $C_{2}$ and of the three-photon amplitude $C_{3}$ in the complex plane of the drive ratio $z$, with the annuli of Eq.~\eqref{eq:cauchy}, solid edges for $C_{2}$ and dashed edges for $C_{3}$. $\Delta_{c}=1$, $\Delta_{a}=-1.0392$, $g=2$, $\kappa=1$, and $\gamma=0.1$.}
\end{figure}

For the cavity and two-level emitter, the coefficients follow in closed form. In the bases $\{|1,0\rangle,|0,1\rangle\}$ and $\{|2,0\rangle,|1,1\rangle\}$,
\begin{equation}
\hat{H}_{1}=\begin{pmatrix}\tilde\Delta_{c}&g\\ g&\tilde\Delta_{a}\end{pmatrix} ,\qquad
\hat{H}_{2}=\begin{pmatrix}2\tilde\Delta_{c}&\sqrt{2}g\\ \sqrt{2}g&\tilde\Delta_{c}+\tilde\Delta_{a}\end{pmatrix} ,
\label{eq:H12}
\end{equation}
with determinants $D_{1}=\tilde\Delta_{c}\tilde\Delta_{a}-g^{2}$ and $D_{2}=2\tilde\Delta_{c}(\tilde\Delta_{c}+\tilde\Delta_{a})-2g^{2}$, neither of them zero under complete decay. From $\hat{V}\phi_{0}=|1,0\rangle+z|0,1\rangle$,
\begin{equation}
\phi_{1}=\begin{pmatrix}u\\ v\end{pmatrix}=-\frac{1}{D_{1}}\begin{pmatrix}w\\ \tilde\Delta_{c}z-g\end{pmatrix} ,\qquad w=\tilde\Delta_{a}-gz .
\label{eq:phi1}
\end{equation}
The drive then gives $\hat{P}_{2}\hat{V}\phi_{1}=\sqrt{2}u|2,0\rangle+(v+zu)|1,1\rangle$, and the $|2,0\rangle$ component of $\phi_{2}=-\hat{H}_{2}^{-1}\hat{P}_{2}\hat{V}\phi_{1}$ is
\begin{equation}
\langle2,0|\phi_{2}\rangle=-\frac{\sqrt{2}}{D_{2}}\left[(\tilde\Delta_{c}+\tilde\Delta_{a})u-g(v+zu)\right] .
\label{eq:phi2comp}
\end{equation}
Since $\hat{a}^{2}|2,0\rangle=\sqrt{2}|0\rangle$, $C_{2}=\sqrt{2}\langle2,0|\phi_{2}\rangle$, and inserting $u$ and $v$ gives $C_{2}=\beta_{0}+\beta_{1}z+\beta_{2}z^{2}$ with
\begin{align}
\beta_{0}&=\frac{2\left(\tilde\Delta_{a}\tilde\Delta_{c}+\tilde\Delta_{a}^{2}+g^{2}\right)}{D_{1}D_{2}} ,\nonumber\\
\beta_{1}&=-\frac{4g\left(\tilde\Delta_{c}+\tilde\Delta_{a}\right)}{D_{1}D_{2}} ,\qquad
\beta_{2}=\frac{2g^{2}}{D_{1}D_{2}} .
\label{eq:betas}
\end{align}
In terms of $w$, the same amplitude reads $C_{2}=2(w^{2}+2\tilde\Delta_{c}w-D_{1})/(D_{1}D_{2})$, so the roots of $C_{2}$ obey
\begin{equation}
w^{2}+2\tilde\Delta_{c}w=D_{1} .
\label{eq:rootw}
\end{equation}
If $g\neq0$, then $\beta_{2}\neq0$ and $C_{2}$ has two roots. For $g=0$, $C_{2}=1/\tilde\Delta_{c}^{2}$ has none. At $\Delta_{c}=1$, $\Delta_{a}=-1.0392$, $g=2$, and $\gamma=0.1$, the roots are $z_{1}=0.044120-1.315486\ii$ and $z_{2}=-0.083320+0.765486\ii$, inside the annulus $0.7681\le|z|\le1.3195$ of Eq.~\eqref{eq:cauchy}. The winding number of $C_{2}$ is $0$, $1$, and $2$ on the circles $|z|=0.5$, $1$, and $3$, which places one root between the first two circles and the other between the last two. The three roots of $C_{3}$, of moduli $0.4024$, $1.1348$, and $2.4814$, lie inside its annulus $0.3343\le|z|\le3.0852$, and none of them coincides with a root of $C_{2}$. Figure~\ref{fig:roots} shows the roots and the two annuli.

The truncated-amplitude method~\cite{Liew2010,Bamba2011} reaches the same condition for $n=2$. It replaces the master equation by the stationary equation $(\hat{H}_{\rm eff}+E\hat{X})\psi=0$ on the states with at most two excitations,
\begin{equation}
\psi=\psi_{00}|0,0\rangle+\psi_{10}|1,0\rangle+\psi_{01}|0,1\rangle+\psi_{20}|2,0\rangle+\psi_{11}|1,1\rangle ,
\label{eq:psitrunc}
\end{equation}
with $\psi_{00}=1$ and the lowering part of $E\hat{X}$ dropped at leading order. The projections onto the four excited states give
\begin{align}
&\tilde\Delta_{c}\psi_{10}+g\psi_{01}+E=0 ,\qquad
\tilde\Delta_{a}\psi_{01}+g\psi_{10}+Ez=0 ,
\label{eq:amp1}\\
&2\tilde\Delta_{c}\psi_{20}+\sqrt{2}g\psi_{11}+\sqrt{2}E\psi_{10}=0 ,\nonumber\\
&\left(\tilde\Delta_{c}+\tilde\Delta_{a}\right)\psi_{11}+\sqrt{2}g\psi_{20}+E\left(\psi_{01}+z\psi_{10}\right)=0 .
\label{eq:amp2}
\end{align}
Equation~\eqref{eq:amp1} gives $\psi_{10}=-Ew/D_{1}$ and $\psi_{01}=-E(\tilde\Delta_{c}z-g)/D_{1}$. With $\psi_{20}=0$, the first relation of Eq.~\eqref{eq:amp2} gives $\psi_{11}=-E\psi_{10}/g$, and the second then gives $g\psi_{01}=(\tilde\Delta_{c}+\tilde\Delta_{a}-gz)\psi_{10}$. Inserting the one-excitation amplitudes and collecting powers of $z$ gives
\begin{equation}
g^{2}z^{2}-2g\left(\tilde\Delta_{c}+\tilde\Delta_{a}\right)z
+\tilde\Delta_{a}\tilde\Delta_{c}+\tilde\Delta_{a}^{2}+g^{2}=0 .
\label{eq:hand}
\end{equation}
Up to the common factor $2/(D_{1}D_{2})$, the coefficients of Eq.~\eqref{eq:hand} are those of Eq.~\eqref{eq:betas}, so the truncated-amplitude roots are the roots of $C_{2}$. The amplitudes $\psi_{10}$, $\psi_{01}$, and $\psi_{11}$ coincide with the components of $E\phi_{1}$ and $E^{2}\phi_{2}$, because both solve the same equations, and block purity identifies them with the leading blocks of the master equation. In the Lindblad calculation, the roots of Eq.~\eqref{eq:hand} give $|C_{2}|$ below $10^{-15}$, against $|\beta_{2}|=0.18$, and the three coefficients of Eq.~\eqref{eq:betas} reproduce the Lindblad values at machine precision at these parameters.

\section{Order of the blockade and the excitation capacity of the matter}\label{sec:order}

An operating point removes the two-photon amplitude at leading order. The pair correlation then falls with a power of the photon number as the drive is reduced.

The second-order correlation is $g^{(2)}(0)=\langle \hat{a}^{\dagger2}\hat{a}^{2}\rangle/\langle \hat{a}^{\dagger}\hat{a}\rangle^{2}$. The parity operator $\hat{\Pi}=e^{\ii\pi\Nop}$ obeys $\hat{\Pi}\hat{X}\hat{\Pi}^{\dagger}=-\hat{X}$ and leaves $\hat{H}_{\rm sys}$ and the dissipators of Eq.~\eqref{eq:master} invariant, so $\hat{\rho}_{\rm ss}(-E)=\hat{\Pi}\hat{\rho}_{\rm ss}(E)\hat{\Pi}^{\dagger}$. Expectation values of operators that commute with $\Nop$ are therefore even in $E$, and we write $\langle \hat{a}^{\dagger}\hat{a}\rangle=c_{2}E^{2}+O(E^{4})$ and $\langle \hat{a}^{\dagger2}\hat{a}^{2}\rangle=c_{4}E^{4}+c_{6}E^{6}+\dots$. At order $E^{2}$, the only block with photons is the leading block $(1,1)$, so block purity gives $c_{2}=\|\hat{a}\phi_{1}\|^{2}$. At order $E^{4}$, the only block with two photons is the leading block $(2,2)$, and since $\hat{a}^{2}\phi_{2}=C_{2}|0\rangle$,
\begin{equation}
c_{4}=\|\hat{a}^{2}\phi_{2}\|^{2}=|C_{2}|^{2} .
\label{eq:c4}
\end{equation}
The operating points, where the pair emission is canceled at leading order, are therefore the roots of $C_{2}$. We say that the blockade has order $p$ if $c_{2j}=0$ for $2\le j\le p+1$ and $c_{2p+4}\neq0$. The correlation then obeys the drive law
\begin{equation}
g^{(2)}(0)=\Cf_{p}\langle \hat{a}^{\dagger}\hat{a}\rangle^{p}
+O\!\left(\langle \hat{a}^{\dagger}\hat{a}\rangle^{p+1}\right) ,\qquad
\Cf_{p}=\frac{c_{2p+4}}{c_{2}^{p+2}} ,
\label{eq:order}
\end{equation}
and at order $p\ge1$ the correlation falls by $10p$~dB per decade of photon number.

To bound the order, let the cavity couple to a general matter system with excitation number $\Nop_{\rm mat}$, whose eigenvalues are $0,1,\dots,K$, so that $\Nop=\hat{a}^{\dagger}\hat{a}+\Nop_{\rm mat}$. The control is $z\hat{Q}^{\dagger}$ with $q=1$, where $\hat{Q}^{\dagger}$ raises $\Nop_{\rm mat}$ by one and commutes with $\hat{a}$, so $\hat{V}=\hat{a}^{\dagger}+z\hat{Q}^{\dagger}$, and the decay is complete in the sense of Sec.~\ref{sec:model}. Consider the functions
\begin{equation}
f_{m}(E)=\Tr\bigl[\hat{P}_{m}\hat{a}^{\dagger2}\hat{a}^{2}\hat{\rho}_{\rm ss}\bigr] .
\label{eq:fm}
\end{equation}
They are even in $E$ by parity. They are nonnegative, because $\hat{a}^{\dagger2}\hat{a}^{2}$ commutes with $\Nop$ and $\hat{P}_{m}\hat{a}^{\dagger2}\hat{a}^{2}\hat{P}_{m}\ge0$, and they sum to $\langle \hat{a}^{\dagger2}\hat{a}^{2}\rangle$. Order $p$ means $\sum_{m}f_{m}=O(E^{2p+4})$, so $0\le f_{m}\le\sum_{m''}f_{m''}=O(E^{2p+4})$ for every $m$. The block $(p+1,p+1)$ is leading at order $2p+2$ and absent at lower orders, so block purity gives
\begin{equation}
f_{p+1}=\|\hat{a}^{2}\phi_{p+1}\|^{2}E^{2p+2}+O(E^{2p+4}) ,
\label{eq:fp1}
\end{equation}
and hence $\hat{a}^{2}\phi_{p+1}=0$. The amplitude $\phi_{p+1}$ itself is nonzero. Write a nonzero vector of $\Hm_{m-1}$ as $\sum_{n\le n_{\max}}|n\rangle\otimes\chi_{n}$, with $n$ the photon number and $\chi_{n_{\max}}\neq0$. The control acts on the matter and conserves $n$, so the component of $\hat{V}$ times this vector with $n_{\max}+1$ photons is $\sqrt{n_{\max}+1}\,|n_{\max}+1\rangle\otimes\chi_{n_{\max}}\neq0$. Thus $\hat{V}$ is injective, and with $\hat{H}_{m}$ invertible, $\phi_{m}\neq0$ follows for every $m$ by induction from $\phi_{0}=|0\rangle$. A nonzero $\phi_{p+1}$ with $\hat{a}^{2}\phi_{p+1}=0$ contains at most one photon, so it carries at least $p$ matter excitations. This requires $p\le K$. Every operating point therefore has order
\begin{equation}
p\le K .
\label{eq:bound}
\end{equation}

The bound uses five properties. The Hamiltonian $\hat{H}_{\rm sys}$ conserves $\Nop$. The matter drive adds one excitation. Every jump lowers $\Nop$ by one, which excludes thermal excitation and pure dephasing. The decay is complete. The cavity is driven, which makes $\hat{V}$ injective. Within these conditions, the bound involves no parameter of $\hat{H}_{\rm sys}$ or of the dissipation, so it is set by the matter alone. For $K=0$, there is no control, and a single mode under a coherent drive, with any number-conserving nonlinearity, has $c_{4}>0$. A two-photon drive of the cavity is a control of charge two, which the bound does not cover. The derivation does not use the value of $z$, so it also covers operating points reached with the cavity driven alone, at $z=0$. At weak drive, the bound is consistent with two earlier observations~\cite{Zubizarreta2020,Karmstrand2023}. For a single two-level emitter, $K=1$, and the correlation can fall no faster than the photon number. Lowering $g^{(2)}(0)$ tenfold by the drive alone then costs a tenfold drop in the photon number, and so in the output flux $\kappa\langle \hat{a}^{\dagger}\hat{a}\rangle$.

For the cavity and two-level emitter, the amplitudes up to $\phi_{3}$ follow in closed form. At a root, the first row of $\hat{H}_{2}\phi_{2}=-\hat{P}_{2}\hat{V}\phi_{1}$ with $\langle2,0|\phi_{2}\rangle=0$ gives $\phi_{2}=-(u/g)|1,1\rangle$, and with $\hat{a}^{\dagger}|1,1\rangle=\sqrt{2}|2,1\rangle$ and $\hat{\sigma}^{+}|1,1\rangle=0$, $\hat{P}_{3}\hat{V}\phi_{2}=-(\sqrt{2}u/g)|2,1\rangle$. In the basis $\{|3,0\rangle,|2,1\rangle\}$,
\begin{equation}
\hat{H}_{3}=\begin{pmatrix}3\tilde\Delta_{c}&\sqrt{3}g\\ \sqrt{3}g&2\tilde\Delta_{c}+\tilde\Delta_{a}\end{pmatrix} ,
\label{eq:H3}
\end{equation}
with determinant $D_{3}=3\tilde\Delta_{c}(2\tilde\Delta_{c}+\tilde\Delta_{a})-3g^{2}$, and $\phi_{3}=-\hat{H}_{3}^{-1}\hat{P}_{3}\hat{V}\phi_{2}$ is
\begin{equation}
\phi_{3}=\frac{w}{D_{1}D_{3}}\left(\sqrt{6}\,|3,0\rangle-\frac{3\sqrt{2}\,\tilde\Delta_{c}}{g}|2,1\rangle\right) .
\label{eq:phi3}
\end{equation}
With $\hat{a}^{2}|3,0\rangle=\sqrt{6}|1,0\rangle$, $\hat{a}^{2}|2,1\rangle=\sqrt{2}|0,1\rangle$, $\hat{a}^{3}|3,0\rangle=\sqrt{6}|0\rangle$, and $\hat{a}|3,0\rangle=\sqrt{3}|2,0\rangle$, Eq.~\eqref{eq:phi3} gives
\begin{align}
\|\hat{a}^{2}\phi_{3}\|^{2}&=\frac{36|w|^{2}\bigl(g^{2}+|\tilde\Delta_{c}|^{2}\bigr)}{g^{2}|D_{1}D_{3}|^{2}} ,\nonumber\\
C_{3}&=\frac{6w}{D_{1}D_{3}} ,\qquad \langle2,0|\hat{a}\phi_{3}\rangle=\frac{3\sqrt{2}\,w}{D_{1}D_{3}} .
\label{eq:twolevel}
\end{align}
If $w=0$, Eq.~\eqref{eq:rootw} gives $D_{1}=0$, which complete decay excludes. Hence $C_{3}\neq0$ at every root of $C_{2}$, and $\|\hat{a}^{2}\phi_{3}\|^{2}>0$. Three-photon emission is therefore not canceled. As $E\to0$, $g^{(3)}(0)=\langle \hat{a}^{\dagger3}\hat{a}^{3}\rangle/\langle \hat{a}^{\dagger}\hat{a}\rangle^{3}$ tends to $|C_{3}|^{2}/c_{2}^{3}$, which is $16.7$ at $z_{2}$ and $2.8$ at $z_{1}$. The ratio $\langle2,1|\phi_{3}\rangle/\langle3,0|\phi_{3}\rangle=-\sqrt{3}\,\tilde\Delta_{c}/g$ reproduces the approximate steady-state relation between these amplitudes found from amplitude equations with the emitter drive alone~\cite[Eq.~(17)]{Noh2020}, here exact at every root of $C_{2}$ with both drives present.

The coefficient $c_{6}$ collects two contributions. In $f_{3}$, the leading block $(3,3)$ gives $\|\hat{a}^{2}\phi_{3}\|^{2}E^{6}$. In $f_{2}$, the only two-photon state of $\Hm_{2}$ is $|2,0\rangle$, with $0$ the matter ground state, and $\hat{a}^{\dagger2}\hat{a}^{2}|2,0\rangle=2|2,0\rangle$. The blocks with $m\le1$ hold at most one photon, and the blocks with $m\ge4$ first appear at order $E^{8}$. Hence
\begin{equation}
c_{6}=\|\hat{a}^{2}\phi_{3}\|^{2}+2\Pp_{2,0}^{(6)} ,
\label{eq:c6}
\end{equation}
where $\Pp_{n,s}^{(k)}$ is the $E^{k}$ coefficient of the population of $|n,s\rangle$. The second term comes from the block $(2,2)$ at order $E^{6}$, which lies below the leading block of that order. The population of $|2,0\rangle$ is $|\langle2,0|\phi_{2}\rangle|^{2}E^{4}+\Pp_{2,0}^{(6)}E^{6}+O(E^{8})$. It is nonnegative for every $E$, and its first term vanishes at a root of $C_{2}$, so $\Pp_{2,0}^{(6)}\ge0$ there. Every operating point of the cavity and two-level emitter therefore has order one, and with $c_{2}=|u|^{2}=|w|^{2}/|D_{1}|^{2}$, the prefactor of Eq.~\eqref{eq:order} obeys
\begin{equation}
\Cf\equiv\Cf_{1}\ge\frac{\|\hat{a}^{2}\phi_{3}\|^{2}}{c_{2}^{3}}
=\frac{36\left(g^{2}+|\tilde\Delta_{c}|^{2}\right)}{g^{2}|D_{3}|^{2}c_{2}^{2}} .
\label{eq:floor}
\end{equation}

The right side of Eq.~\eqref{eq:floor} is the prefactor of the truncated pure state. Let a pure state have the component $E^{m}\phi_{m}+O(E^{m+2})$ in $\Hm_{m}$, as the stationary state $\Psi=\sum_{m}E^{m}\phi_{m}$ of $\hat{H}_{\rm eff}+E\hat{V}$ does. It gives the same $c_{2}$. Its $|2,0\rangle$ amplitude is $E^{2}\langle2,0|\phi_{2}\rangle+O(E^{4})$, which is of order $E^{4}$ at a root, so its squared modulus first enters at order $E^{8}$. At order $E^{6}$, such a state contributes only $\|\hat{a}^{2}\phi_{3}\|^{2}$, at every excitation cutoff that retains $\Hm_{3}$, and a cutoff at two excitations gives zero. At $z_{2}$, Eq.~\eqref{eq:floor} gives $\Cf\ge21.96$.

The bound of Eq.~\eqref{eq:bound} fixes the exponent of the drive law, not its prefactor. At the emitter-like polariton resonance, $\Delta_{a}\simeq g^{2}/\Delta_{c}$ with $|\Delta_{c}|\gg g,\kappa$, the polariton is almost the bare emitter. Its linewidth $-2\operatorname{Im}\varepsilon$ is close to $\gamma+\kappa g^{2}/\Delta_{c}^{2}$, the emitter loss plus the decay through the detuned cavity. As this width shrinks, $c_{2}$ grows and the prefactor $\Cf=c_{6}/c_{2}^{3}$ falls. At $\Delta_{c}=-10$, $\Delta_{a}=-0.0310$, and $g=0.558$, it falls from $2.1\times10^{-9}$ at $\gamma=0.01$, with $|z|=36$, to $4.1\times10^{-12}$ at $\gamma=10^{-3}$, and levels off near $8\times10^{-13}$ as $\gamma\to0$, where the width reduces to the cavity-induced rate $\kappa g^{2}/\Delta_{c}^{2}=3.1\times10^{-3}$. Retuning $\Delta_{a}$ to the resonance at $\Delta_{c}=-30$ lowers this rate to $3.5\times10^{-4}$ and the prefactor to $1.6\times10^{-17}$ at $\gamma=10^{-5}$, with $|z|=108$. At these points the emitter is driven far harder than the cavity, and at $\Delta_{c}=-10$ and $\gamma=0.01$ the second term of Eq.~\eqref{eq:c6} carries $99.8\%$ of $c_{6}$. The emitter population is about $320$ times the photon number, so the expansion in $E$ fails at a small photon number. The full steady state follows $g^{(2)}(0)=\Cf\langle \hat{a}^{\dagger}\hat{a}\rangle$ to $1\%$ at $\langle \hat{a}^{\dagger}\hat{a}\rangle=5.2\times10^{-6}$ but not at $10^{-5}$. At stronger drive the emitter saturates. The photon number levels off near $1.5\times10^{-3}$, and $g^{(2)}(0)$ rises from $10^{-9}$ to $10^{-6}$ as $E$ grows from $6\times10^{-4}$ to $3\times10^{-3}$.

\begin{figure*}[t]
\includegraphics[width=\textwidth]{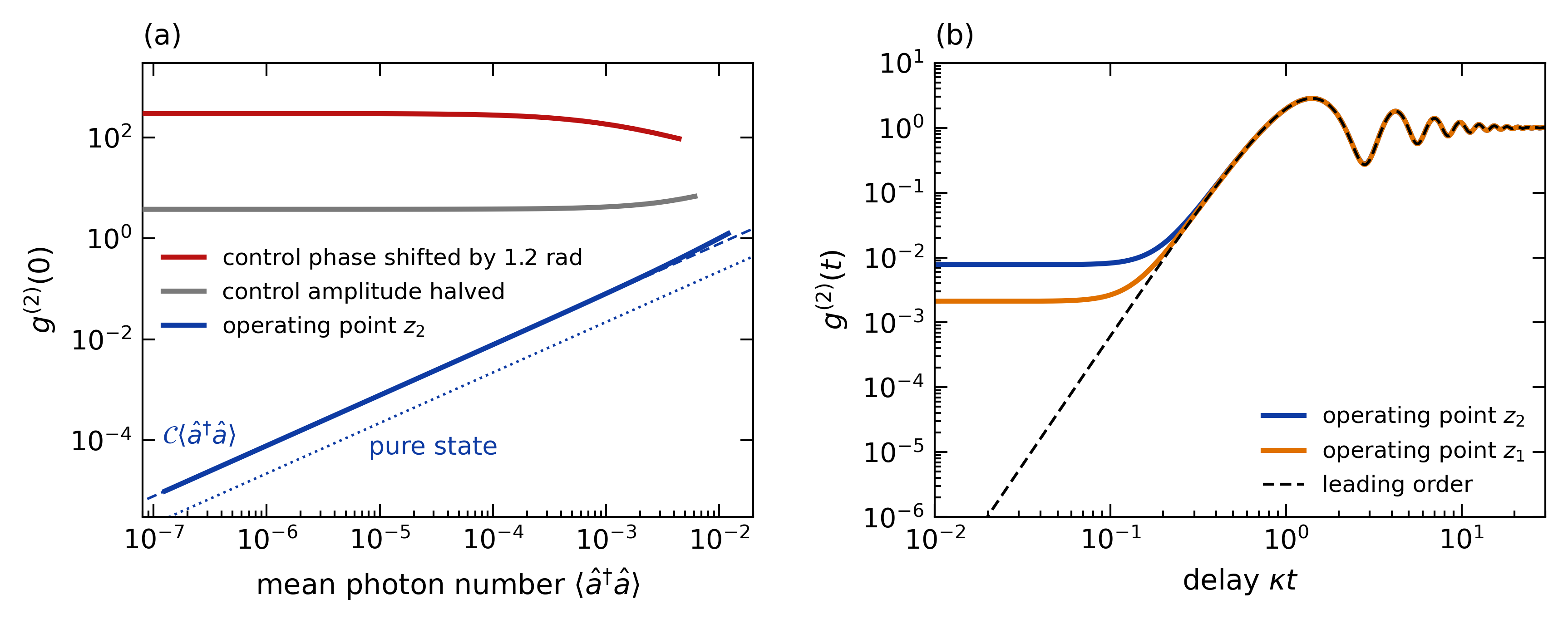}
\caption{\label{fig:law}(a) $g^{(2)}(0)$ against $\langle \hat{a}^{\dagger}\hat{a}\rangle$, on logarithmic axes, from the full master equation at the operating point $z_{2}$ and at the controls $z_{2}e^{1.2\ii}$ and $z_{2}/2$, for drive amplitudes $10^{-3}\le E\le0.3$. Thin lines give $\Cf\langle \hat{a}^{\dagger}\hat{a}\rangle$, with $\Cf=c_{6}/c_{2}^{3}$ from the weak-drive expansion (dashed) and with $\Cf$ replaced by the pure-state value of Eq.~\eqref{eq:floor} (dotted). (b) $g^{(2)}(t)$ against the delay $t$, on logarithmic axes, from the full master equation at the operating points $z_{1}$ and $z_{2}$ with $\langle \hat{a}^{\dagger}\hat{a}\rangle=10^{-4}$, and its leading order in $E$ (dashed). $\Delta_{c}=1$, $\Delta_{a}=-1.0392$, $g=2$, $\kappa=1$, and $\gamma=0.1$.}
\end{figure*}

Figure~\ref{fig:law}(a) shows the drive law in the full master equation, solved without expansion in $E$. At the root $z_{2}$, the two-photon population at the weakest drives is of order $10^{-20}$, far below the double-precision resolution relative to the vacuum population, so the linear system for the steady state is solved in $45$-digit arithmetic. Raising the photon cutoff from five to nine changes the curves by less than $0.23\%$ at the largest drive. At $z_{2}$, the correlation falls with slope one. The bound of Eq.~\eqref{eq:bound} allows at most one for $K=1$, and the cancellation at the root gives at least one. The correlation follows $\Cf\langle \hat{a}^{\dagger}\hat{a}\rangle$ to within $1\%$ for $\langle \hat{a}^{\dagger}\hat{a}\rangle\le2.5\times10^{-4}$, and at the smallest drive, $g^{(2)}(0)/\langle \hat{a}^{\dagger}\hat{a}\rangle=77.936$ agrees with $\Cf$ to $4\times10^{-6}$ relative. When the phase or the amplitude of the control departs from the root, the cancellation is lost, $c_{4}=|C_{2}|^{2}$ is nonzero, and $g^{(2)}(0)$ saturates at $c_{4}/c_{2}^{2}$ as the drive is reduced, at $297.7$ and $3.767$ for the two controls shown. For a small relative error $\delta$ in the amplitude of the control, or a phase error of $\delta$ radians, this floor is $|z_{j}C_{2}'(z_{j})|^{2}\delta^{2}/c_{2}^{2}$, which is $5.3\,\delta^{2}$ at $z_{2}$ and $2.6\,\delta^{2}$ at $z_{1}$.

Figure~\ref{fig:law}(b) shows the correlation at nonzero delay, $g^{(2)}(t)=\langle \hat{a}^{\dagger}(0)\hat{a}^{\dagger}(t)\hat{a}(t)\hat{a}(0)\rangle/\langle \hat{a}^{\dagger}\hat{a}\rangle^{2}$, which follows from the state that a photon emission leaves behind. To leading order in $E$, the blocks of $\hat{a}\hat{\rho}_{\rm ss}\hat{a}^{\dagger}$ that enter are leading blocks of $\hat{\rho}_{\rm ss}$, so by block purity an emission maps $\Psi$ onto a state proportional to $|0\rangle+E\hat{a}\phi_{2}/u$, with $u=\langle1,0|\phi_{1}\rangle$. The drive and $\hat{H}_{\rm eff}$ then return this state to $\Psi$, and its one-excitation part relaxes as $\phi_{1}+e^{-\ii\hat{H}_{1}t}(\hat{a}\phi_{2}/u-\phi_{1})$. Hence, for a charge-one control and any matter system,
\begin{equation}
g^{(2)}(t)=\frac{\bigl|\langle1,0|\phi_{1}+e^{-\ii\hat{H}_{1}t}(\hat{a}\phi_{2}/u-\phi_{1})\rangle\bigr|^{2}}{|u|^{2}}
\label{eq:g2gen}
\end{equation}
at leading order in $E$. For the two-level emitter at a root of $C_{2}$, $\phi_{2}=-(u/g)|1,1\rangle$ gives $\hat{a}\phi_{2}/u=-|0,1\rangle/g$. The emission leaves the emitter excited with amplitude $-E/g$ at every root, and with Eq.~\eqref{eq:phi1}, Eq.~\eqref{eq:g2gen} becomes
\begin{equation}
g^{(2)}(t)=\Bigl|1-\langle1,0|e^{-\ii\hat{H}_{1}t}|1,0\rangle+\frac{\tilde\Delta_{c}}{g}\langle1,0|e^{-\ii\hat{H}_{1}t}|0,1\rangle\Bigr|^{2} .
\label{eq:g2tau}
\end{equation}
Equation~\eqref{eq:g2tau} does not contain $z$, so both operating points have the same delay dependence at weak drive. Right after the emission, the excited emitter feeds the cavity with an amplitude that cancels the drive, so the photon amplitude starts with zero slope. Since $\hat{H}_{1}(|1,0\rangle-\tilde\Delta_{c}|0,1\rangle/g)=-(D_{1}/g)|0,1\rangle$, Eq.~\eqref{eq:g2tau} starts as $g^{(2)}(t)=|D_{1}|^{2}t^{4}/4$. The cancellation that defines the operating point thus also delays the refilling of the cavity. The correlation reaches $1/2$ at $\kappa t=0.60$. The photon amplitude then beats between its stationary value and the free oscillation of the two polaritons, which lie about $2.2\kappa$ from the drive frequency. The correlation reaches $2.84$ at $\kappa t=1.41$ and returns to one at a rate set by the amplitude decay rates $-\operatorname{Im}\varepsilon$ of the polaritons, of which the smaller is $0.17\kappa$. In the full master equation at $\langle \hat{a}^{\dagger}\hat{a}\rangle=10^{-4}$, the curve starts instead from $g^{(2)}(0)=\Cf\langle \hat{a}^{\dagger}\hat{a}\rangle$ and stays near this value up to $t\simeq(4\Cf\langle \hat{a}^{\dagger}\hat{a}\rangle)^{1/4}/|D_{1}|^{1/2}$, which is $0.19/\kappa$ at $z_{2}$ and $0.13/\kappa$ at $z_{1}$. For $\kappa t>0.3$, both curves follow Eq.~\eqref{eq:g2tau} to within $7\times10^{-3}$ in absolute value. The truncated pure state contains $\phi_{1}$ and $\phi_{2}$, so it reproduces Eq.~\eqref{eq:g2tau}, but at zero delay it misses the term $2\Pp_{2,0}^{(6)}$ of Eq.~\eqref{eq:c6}.

\section{The jump-created residual}\label{sec:residual}

At a root of $C_{2}$, Eq.~\eqref{eq:c6} splits the residual into the pure-state part and the population $\Pp_{2,0}^{(6)}$ of a block below the leading ones, which block purity does not cover.

For vectors $x=(x_{0},x_{1},\dots)$ with $x_{m}\in\Hm_{m}$, define the operator
\begin{equation}
(\hat{G}x)_{m}=-\ii\left(\hat{H}_{m}x_{m}+\hat{V}x_{m-1}\right) .
\label{eq:G}
\end{equation}
By Eq.~\eqref{eq:phi}, $\hat{G}\phi=0$ for $\phi=(\phi_{0},\phi_{1},\dots)$. The operator $\hat{G}$ is block lower triangular, with diagonal blocks $0$ on $\Hm_{0}$ and $-\ii \hat{H}_{m}$ for $m\ge1$, so $(\hat{G}x)_{m}$ involves only $x_{0},\dots,x_{m}$. Its zero eigenvalue is simple, its other eigenvalues $-\ii\varepsilon$ have real parts $\operatorname{Im}\varepsilon<0$, and its image lies in the subspace $x_{0}=0$, on which it is stable.

The blocks $\hat{\tau}_{mm'}=\hat{\rho}^{(m+m'+2)}_{mm'}$ are the first nonvanishing blocks below the leading ones. In Eq.~\eqref{eq:blocks} at order $m+m'+2$, their jump term is the leading block $\phi_{m+1}\phi_{m'+1}^{\dagger}$. The commutator of Eq.~\eqref{eq:recursion} supplies the leading blocks $\phi_{m+1}\phi_{m'}^{\dagger}$ and $\phi_{m}\phi_{m'+1}^{\dagger}$, through $\hat{V}^{\dagger}$ on the left and $\hat{V}$ on the right, and the blocks $\hat{\tau}_{m-1,m'}$ and $\hat{\tau}_{m,m'-1}$, through $\hat{V}$ on the left and $\hat{V}^{\dagger}$ on the right. Collecting the terms that contain $\hat{\tau}$ on the left side of the equation gives
\begin{equation}
\hat{G}\hat{\tau}+\hat{\tau} \hat{G}^{\dagger}=\ii \hat{V}^{\dagger}\phi_{+}\phi^{\dagger}-\ii\phi\phi_{+}^{\dagger}\hat{V}
-\sum_{\mu}\Gamma_{\mu}(\hat{L}_{\mu}\phi_{+})(\hat{L}_{\mu}\phi_{+})^{\dagger} ,
\label{eq:sub}
\end{equation}
where $(\phi_{+})_{m}=\phi_{m+1}$. A jump that lowers $\Nop$ by two or more maps a block of index sum at least $m+m'+4$, which is absent at order $m+m'+2$, so such a jump does not enter.

To solve Eq.~\eqref{eq:sub}, let $\ell_{\mu}=\langle0|\hat{L}_{\mu}\phi_{1}\rangle$ and $\lambda=\langle0|\hat{V}^{\dagger}\phi_{1}\rangle$. Since $\hat{V}\phi_{0}=-\hat{H}_{1}\phi_{1}$, $\lambda=-\langle\phi_{1}|\hat{H}_{1}^{\dagger}\phi_{1}\rangle$, and Eq.~\eqref{eq:Heff} with $\hat{L}_{\mu}\phi_{1}=\ell_{\mu}|0\rangle$ gives
\begin{equation}
2\operatorname{Im}\lambda=-\sum_{\mu}\Gamma_{\mu}|\ell_{\mu}|^{2} .
\label{eq:lambda}
\end{equation}
Define $\alpha$ by $\alpha_{0}=0$ and $(\hat{G}\alpha)_{m}=\ii(\hat{V}^{\dagger}\phi_{m+1}-\lambda\phi_{m})$. The component $m=0$ of the right side vanishes by the definition of $\lambda$, and the components $m\ge1$ are solved in turn because each $\hat{H}_{m}$ is invertible. Define further $(y_{\mu})_{0}=0$ and $(y_{\mu})_{m}=\hat{L}_{\mu}\phi_{m+1}-\ell_{\mu}\phi_{m}$ for $m\ge1$, so that $\hat{L}_{\mu}\phi_{+}=\ell_{\mu}\phi+y_{\mu}$, and
\begin{equation}
\zeta_{\mu}=\int_{0}^{\infty}e^{\hat{G}t}y_{\mu}\,\dd t ,\qquad
\hat{\Lambda}_{\mu}=\int_{0}^{\infty}e^{\hat{G}t}y_{\mu}y_{\mu}^{\dagger}e^{\hat{G}^{\dagger}t}\,\dd t .
\label{eq:zetaLambda}
\end{equation}
Both integrals converge because $y_{\mu}$ lies in the subspace $x_{0}=0$, and they satisfy $\hat{G}\zeta_{\mu}=-y_{\mu}$ and $\hat{G}\hat{\Lambda}_{\mu}+\hat{\Lambda}_{\mu}\hat{G}^{\dagger}=-y_{\mu}y_{\mu}^{\dagger}$. Then
\begin{equation}
\hat{\tau}=\theta\,\phi\phi^{\dagger}+\alpha\phi^{\dagger}+\phi\alpha^{\dagger}
+\sum_{\mu}\Gamma_{\mu}\left(\hat{\Lambda}_{\mu}+\ell_{\mu}\phi\zeta_{\mu}^{\dagger}+\bar\ell_{\mu}\zeta_{\mu}\phi^{\dagger}\right)
\label{eq:tausol}
\end{equation}
solves Eq.~\eqref{eq:sub} for every $\theta$. With $\hat{G}\phi=0$, the $\alpha$ terms give the first two terms on the right side of Eq.~\eqref{eq:sub} plus $2\operatorname{Im}\lambda\,\phi\phi^{\dagger}$. The $\Gamma_{\mu}$ terms give $-\sum_{\mu}\Gamma_{\mu}(y_{\mu}y_{\mu}^{\dagger}+\ell_{\mu}\phi y_{\mu}^{\dagger}+\bar\ell_{\mu}y_{\mu}\phi^{\dagger})$. By Eq.~\eqref{eq:lambda}, the sum of the two is the right side of Eq.~\eqref{eq:sub}, since $(\ell_{\mu}\phi+y_{\mu})(\ell_{\mu}\phi+y_{\mu})^{\dagger}=(\hat{L}_{\mu}\phi_{+})(\hat{L}_{\mu}\phi_{+})^{\dagger}$. The kernel of the map $\hat{Y}\mapsto \hat{G}\hat{Y}+\hat{Y}\hat{G}^{\dagger}$ is spanned by $\phi\phi^{\dagger}$, so Eq.~\eqref{eq:sub} fixes $\hat{\tau}$ up to the term in $\theta$. The vacuum block of $\hat{\tau}$ is $\theta|0\rangle\langle0|$, and $\Tr\hat{\rho}^{(2)}=0$ gives $\theta=-\|\phi_{1}\|^{2}$. The term in $\theta$ does not affect the population of $|2,0\rangle$ at a root of $C_{2}$.

At a root of $C_{2}$, $\langle2,0|\phi_{2}\rangle=0$, so every term of Eq.~\eqref{eq:tausol} that contains $\phi_{2}$ drops out of the $|2,0\rangle$ population, and $\Pp_{2,0}^{(6)}=\langle2,0|\hat{\tau}_{22}|2,0\rangle=\sum_{\mu}\Gamma_{\mu}\langle2,0|\hat{\Lambda}_{\mu}|2,0\rangle$. Since $\hat{G}$ is block lower triangular and $(y_{\mu})_{0}=0$, the components of $e^{\hat{G}t}y_{\mu}$ in $\Hm_{1}\oplus\Hm_{2}$ evolve under the restriction
\begin{equation}
\hat{A}=-\ii\begin{pmatrix}\hat{H}_{1}&0\\ \hat{P}_{2}\hat{V}\hat{P}_{1}&\hat{H}_{2}\end{pmatrix} ,\qquad
y_{\mu}=\begin{pmatrix}\hat{L}_{\mu}\phi_{2}-\ell_{\mu}\phi_{1}\\
\hat{L}_{\mu}\phi_{3}-\ell_{\mu}\phi_{2}\end{pmatrix} .
\label{eq:yA}
\end{equation}
This gives the jump formula
\begin{equation}
\Pp_{2,0}^{(6)}=\sum_{\mu}\Gamma_{\mu}\int_{0}^{\infty}|T_{\mu}(t)|^{2}\,\dd t ,\qquad
T_{\mu}(t)=\langle2,0|e^{\hat{A}t}y_{\mu}\rangle ,
\label{eq:jump}
\end{equation}
where the sum runs over the jumps that lower $\Nop$ by one. The restriction of $\hat{\Lambda}_{\mu}$ to $\Hm_{1}\oplus\Hm_{2}$ also solves $\hat{A}\hat{\Lambda}_{\mu}+\hat{\Lambda}_{\mu}\hat{A}^{\dagger}=-y_{\mu}y_{\mu}^{\dagger}$. Together with Eq.~\eqref{eq:c6}, Eq.~\eqref{eq:jump} gives the exact prefactor of the drive law in terms of the amplitudes $\phi_{1}$, $\phi_{2}$, and $\phi_{3}$ and of one Lyapunov equation per channel for an operator on $\Hm_{1}\oplus\Hm_{2}$.

The jump formula has a direct reading in terms of quantum trajectories~\cite{Carmichael1993}. Between jumps, the system follows the pure state $\Psi=\sum_{m}E^{m}\phi_{m}$, whose two-photon amplitude vanishes at order $E^{2}$ at the root. A jump $\hat{L}_{\mu}$ occurs at rate $\Gamma_{\mu}|\ell_{\mu}|^{2}E^{2}$ and replaces $\Psi$ by $\hat{L}_{\mu}\Psi/(E\ell_{\mu})$. The one- and two-excitation parts of the post-jump state differ from those of $\Psi$ by $E(y_{\mu})_{1}/\ell_{\mu}$ and $E^{2}(y_{\mu})_{2}/\ell_{\mu}$. The cancellation that defines the operating point holds for the stationary amplitudes only. While the state relaxes back to $\Psi$, its two-photon amplitude $E^{2}T_{\mu}(t)/\ell_{\mu}$ starts from the two-excitation deviation and is fed by the one-excitation deviation through the block $\hat{P}_{2}\hat{V}\hat{P}_{1}$ of $\hat{A}$. The jump rate times the time integral of $|T_{\mu}|^{2}$ gives Eq.~\eqref{eq:jump}. The derivation above makes this picture exact at order $E^{6}$.

\begin{figure*}[t]
\includegraphics[width=\textwidth]{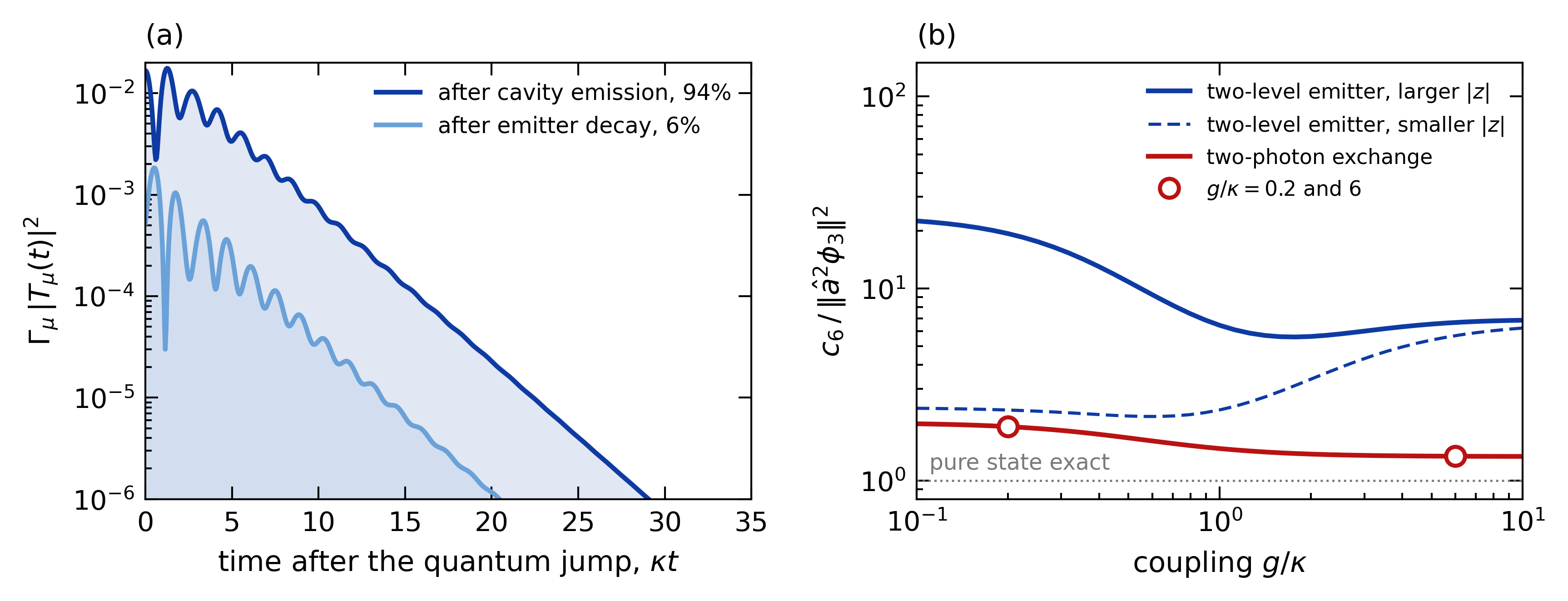}
\caption{\label{fig:mech}(a) Jump-created two-photon term $\Gamma_{\mu}|T_{\mu}(t)|^{2}$ of Eq.~\eqref{eq:jump} after a cavity emission and after an emitter decay, at the operating point $z_{2}$ of Fig.~\ref{fig:law}(a). The percentages, not the shaded areas, give the shares of $\Pp_{2,0}^{(6)}$. (b) Ratio of the exact $c_{6}$ to the pure-state value $\|\hat{a}^{2}\phi_{3}\|^{2}$ against the coupling $g$, at the operating points of the cavity and two-level emitter with $\Delta_{c}=\Delta_{a}=0$ and $\gamma=0.1$ (both roots), and of the cavity with two-photon-exchange coupling at $\Delta_{c}=\Delta_{a}=0$, $\gamma=\kappa$, and emitter drive $-E^{2}/g$. Circles mark the two-photon-exchange points at $g/\kappa=0.2$ and $6$ of Table~\ref{tab:dense}, and the dotted line marks the ratio one.}
\end{figure*}

Figure~\ref{fig:mech}(a) shows the two terms of Eq.~\eqref{eq:jump} at $z_{2}$. Each jump leaves a two-photon amplitude that oscillates and decays. At late times it decays with the slowest decay rate of $\hat{A}$, $0.1724\kappa$. This is the amplitude decay rate $-\operatorname{Im}\varepsilon$ of the narrower polariton, which also sets the late part of Fig.~\ref{fig:law}(b). The cavity emission carries $94\%$ of $\Pp_{2,0}^{(6)}$. This split refers to separate photon counting of the cavity and emitter outputs. The total $\Pp_{2,0}^{(6)}$ is a term of the master equation and does not depend on how the outputs are detected. At this operating point, the cavity emission occurs about nine times more often than the emitter decay, $\kappa|\ell_{1}|^{2}/(\gamma|\ell_{2}|^{2})=9.2$, and the two-photon amplitude it leaves, $|T_{1}(0)/\ell_{1}|=0.36$, is also larger than that left by the emitter decay, $|T_{2}(0)/\ell_{2}|=0.20$. The jump formula reproduces the Lindblad value $\Pp_{2,0}^{(6)}=0.0560733$ to better than $10^{-13}$ relative. A solution of the Lyapunov equation by the Bartels--Stewart algorithm~\cite{Bartels1972}, a sum over the eigenvalues of $\hat{A}$, and quadrature of $|T_{\mu}|^{2}$ give the same two channel terms.

Any pure state of the form discussed in Sec.~\ref{sec:order} has the prefactor $\Cf^{\rm pure}=\|\hat{a}^{2}\phi_{3}\|^{2}/c_{2}^{3}$. Equation~\eqref{eq:c6} then gives
\begin{equation}
\frac{\Cf}{\Cf^{\rm pure}}=1+\frac{2\Pp_{2,0}^{(6)}}{\|\hat{a}^{2}\phi_{3}\|^{2}} .
\label{eq:factor}
\end{equation}
For the two-level emitter, the factor exceeds one at every operating point. At a root, $\langle2,0|\phi_{2}\rangle=0$, so the cavity channel starts at $T_{1}(0)=\langle2,0|\hat{a}\phi_{3}\rangle$, which is nonzero by Eq.~\eqref{eq:twolevel}. Since $T_{1}(t)$ is continuous and $\Gamma_{1}=\kappa>0$, this channel has a positive integral, and $\Pp_{2,0}^{(6)}>0$.

The jump formula extends to two-photon exchange, with the order-matched emitter drive of Sec.~\ref{sec:poly}. There $\Nop=\hat{a}^{\dagger}\hat{a}+2\hat{\sigma}^{+}\hat{\sigma}^{-}$, the emitter jump lowers $\Nop$ by two, and the control enters at order $E^{2}$. The derivation carries over with three changes. First, a jump that lowers $\Nop$ by two carries the block $(m+2,m'+2)$ into $(m,m')$. At order $m+m'+2$, that block has index sum $m+m'+4$ and vanishes, so only the cavity jump enters Eq.~\eqref{eq:sub}. Second, the control commutator at order $m+m'+2$ acts on blocks of order $m+m'$. Two of its four terms, $\bar z\hat{\sigma}^{-}\hat{\rho}^{(m+m')}_{m+2,m'}$ and $\hat{\rho}^{(m+m')}_{m,m'+2}z\hat{\sigma}^{+}$, refer to blocks of index sum $m+m'+2$ and vanish. The other two, $z\hat{\sigma}^{+}\hat{\tau}_{m-2,m'}$ and $\bar z\hat{\tau}_{m,m'-2}\hat{\sigma}^{-}$, enter $\hat{G}$, which becomes $\hat{G}'$ with
\begin{equation}
(\hat{G}'x)_{m}=-\ii\left(\hat{H}_{m}x_{m}+\hat{a}^{\dagger}x_{m-1}+z\hat{\sigma}^{+}x_{m-2}\right) .
\label{eq:Gtpe}
\end{equation}
The amplitude recursion of Eq.~\eqref{eq:phiq} with $q=2$ is $\hat{G}'\phi=0$, so $\phi$ remains the null vector. Every step of the solution then carries over with $\hat{V}^{\dagger}$ replaced by $\hat{a}$ in the source term, in $\lambda$, and in $\alpha$. Third, $\hat{\sigma}^{+}$ raises $\Nop$ by two and does not connect $\Hm_{1}$ to $\Hm_{2}$, and its action from $\Hm_{0}$ drops out because $(y_{\mu})_{0}=0$ is preserved. The components of $e^{\hat{G}'t}y_{\mu}$ in $\Hm_{1}\oplus\Hm_{2}$ therefore evolve under $\hat{A}$ of Eq.~\eqref{eq:yA} with $\hat{V}$ replaced by $\hat{a}^{\dagger}$, and Eq.~\eqref{eq:jump} holds with the cavity channel alone.

Figure~\ref{fig:mech}(b) shows the factor of Eq.~\eqref{eq:factor} against the coupling. For the resonant cavity and two-level emitter, it lies between $2.15$ and $22.5$ for $0.1\le g/\kappa\le10$ and is largest at weak coupling at the root of larger modulus. By Eqs.~\eqref{eq:phi1}, \eqref{eq:rootw}, and~\eqref{eq:twolevel}, the two roots of $C_{2}$ have the same ratio of emitter to photon population, the same jump rates per photon, the same moduli $|T_{\mu}(0)/\ell_{\mu}|$, and the same ratio $\|\hat{a}^{2}\phi_{3}\|^{2}/c_{2}$. They differ in the components of the post-jump state that contain an emitter excitation, which do not enter $T_{\mu}(0)$. At weak coupling, the root of larger modulus needs an emitter drive about $\kappa/g$ times the cavity drive. A jump then leaves the amplitudes that contain an emitter excitation $30$ to $35$ times farther from their stationary values at $g/\kappa=0.1$ than at the other root, and their relaxation through the coupling refills the two-photon state. For two-photon exchange, the factor ranges from $1.33$ to $1.97$. The pure-state value thus underestimates the residual in both models over the range of couplings shown.

\begin{figure*}[t]
\includegraphics[width=\textwidth]{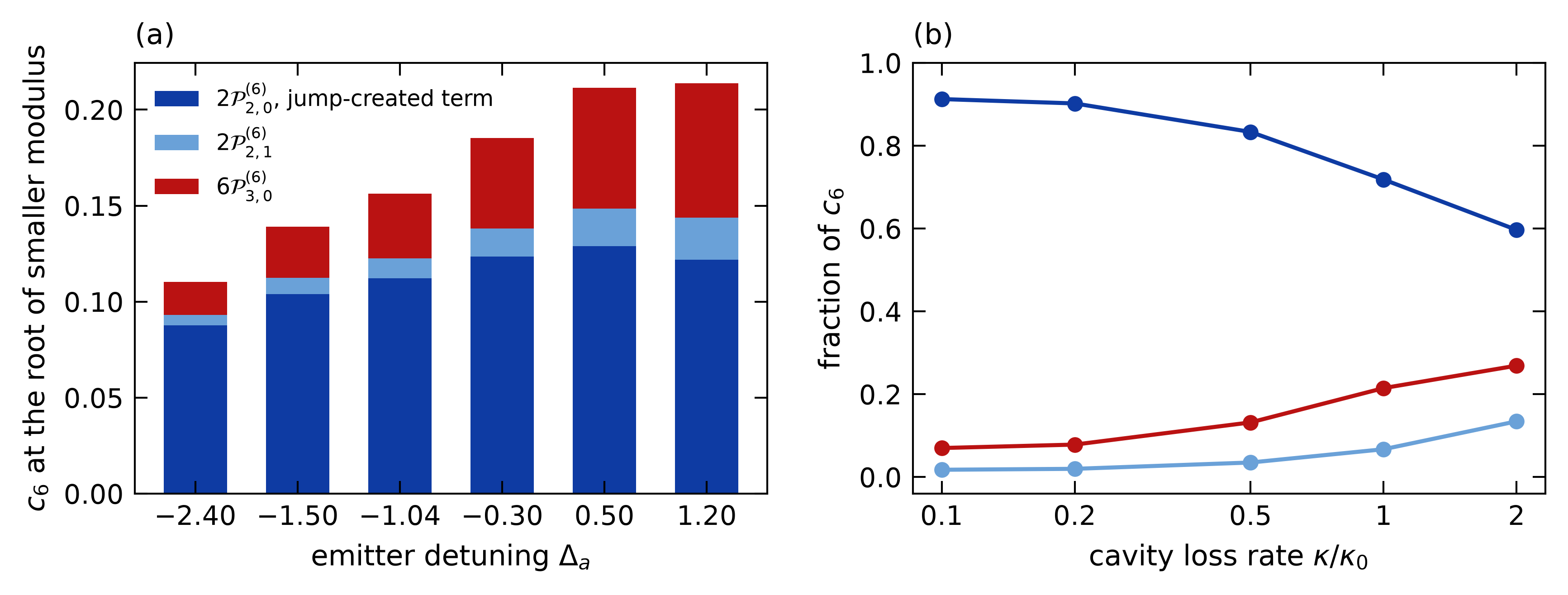}
\caption{\label{fig:budget}Terms of $c_{6}$ in Eq.~\eqref{eq:c6split} at the root of $C_{2}$ of smaller modulus, for the cavity and two-level emitter. (a) Against the emitter detuning, at $\Delta_{c}=1$, $g=2$, $\kappa=1$, and $\gamma=0.1$, with the six detunings placed at equal spacing on the horizontal axis. (b) Fractions of $c_{6}$ against the cavity loss rate $\kappa$, in units of the loss rate $\kappa_{0}$ of (a), with $\Delta_{c}=\kappa_{0}$, $\Delta_{a}=-1.0392\,\kappa_{0}$, $g=2\kappa_{0}$, and $\gamma=0.1\,\kappa_{0}$. Colors as in (a).}
\end{figure*}

For the cavity and two-level emitter, the pure-state term itself splits over $|3,0\rangle$ and $|2,1\rangle$, the two three-excitation states with two or more photons, and at order $E^{6}$ the residual reads
\begin{equation}
c_{6}=2\Pp_{2,0}^{(6)}+2\Pp_{2,1}^{(6)}+6\Pp_{3,0}^{(6)} .
\label{eq:c6split}
\end{equation}
Figure~\ref{fig:budget} shows how $c_{6}$ divides among the three terms. The main example, $\Delta_{a}=-1.0392$, is one of the detunings of Fig.~\ref{fig:budget}(a), and its terms follow the trend of its neighbors. The jump-created term $2\Pp_{2,0}^{(6)}$ is the largest at every emitter detuning shown and carries from $60\%$ to $91\%$ of $c_{6}$ over the cavity loss rates shown. Its share falls as $\kappa$ grows. A larger $\kappa$ makes cavity emissions more frequent but shortens the relaxation that follows each of them, and the slowest decay rate of $\hat{A}$ rises from $0.05\,\kappa_{0}$ to $0.31\,\kappa_{0}$ over the range of Fig.~\ref{fig:budget}(b). The two-photon population that each emission leaves, integrated over this relaxation, falls faster than the emission rate grows, and faster than the pure-state terms fall.

\begin{table*}[t]
\caption{\label{tab:dense}Leading coefficient of $g^{(2)}(0)$ at operating points. The columns give the coefficient of $E^{2}$ from the full steady state extrapolated to $E\to0$, the value $c_{6}/c_{2}^{2}$ from Eqs.~\eqref{eq:c6} and~\eqref{eq:jump}, and the pure-state value $\|\hat{a}^{2}\phi_{3}\|^{2}/c_{2}^{2}$. Dividing a column by $c_{2}$ gives the corresponding prefactor $\Cf$ of Eq.~\eqref{eq:order}. The two-level emitter is at $z_{2}$ with $\Delta_{c}=1$, $\Delta_{a}=-1.0392$, $g=2$, and $\gamma=0.1$. For two-photon exchange, $\Delta_{c}=\Delta_{a}=0$, $\gamma=\kappa$, and the emitter drive is $-E^{2}/g$.}
\begin{ruledtabular}
\begin{tabular}{lccc}
Operating point & Full steady state & Jump formula & Pure state\\
\hline
Two-level emitter, $z_{2}$ & $9.824799$ & $9.824800$ & $2.768$ \\
Two-photon exchange, $g/\kappa=0.2$ & $22.68722$ & $22.68782$ & $11.89$ \\
Two-photon exchange, $g/\kappa=1$ & $0.9386665$ & $0.9386667$ & $0.6400$ \\
Two-photon exchange, $g/\kappa=6$ & $1.018164\times10^{-3}$ & $1.018164\times10^{-3}$ & $7.610\times10^{-4}$ \\
\end{tabular}
\end{ruledtabular}
\end{table*}

Table~\ref{tab:dense} tests the jump formula against the full steady state, computed without expansion in $E$. The coefficient of $E^{2}$ in $g^{(2)}(0)$ is obtained from the null vector of the full Liouvillian, solved in $45$-digit arithmetic at $E=0.08$, $0.04$, and $0.02$, by two Richardson steps in $E^{2}$. Photon cutoffs five and six give the same values to $10^{-8}$ relative. Each value from the jump formula agrees with the full steady state to better than $3\times10^{-5}$ relative, the size of the remaining extrapolation error, and each pure-state value falls below it by the factor of Eq.~\eqref{eq:factor}. At $z_{2}$, this factor is $3.55$, the ratio of the dashed to the dotted line in Fig.~\ref{fig:law}(a).

The derivations of Secs.~\ref{sec:model} and~\ref{sec:order} and of this section apply to any matter system. We test them on four models at random parameters. Besides the detuning term $\Delta_{a}\hat{\sigma}^{+}\hat{\sigma}^{-}$ or $\Delta_{a}\hat{b}^{\dagger}\hat{b}$, each model has its own matter terms and coupling. The two-level emitter has $g(\hat{a}^{\dagger}\hat{\sigma}^{-}+\hat{\sigma}^{+}\hat{a})$. The three-level ladder has $(\eta/2)\hat{b}^{\dagger2}\hat{b}^{2}+g(\hat{a}^{\dagger}\hat{b}+\hat{b}^{\dagger}\hat{a})$, with the anharmonic mode $\hat{b}$ truncated to three levels, so that $K=2$ and the upper transition has the matrix element $\sqrt{2}$ of an oscillator, as in a transmon. The two coupled Kerr modes have $U\hat{b}^{\dagger2}\hat{b}^{2}+J(\hat{a}^{\dagger}\hat{b}+\hat{b}^{\dagger}\hat{a})$, for which $K$ is unbounded, and two-photon exchange has $g(\hat{a}^{\dagger2}\hat{\sigma}^{-}+\hat{\sigma}^{+}\hat{a}^{2})$. The jumps are $\hat{a}$ at rate $\kappa$ and the matter lowering operator, $\hat{\sigma}^{-}$ or $\hat{b}$, at rate $\gamma$. Table~\ref{tab:checks} lists the controls, the parameter ranges, and the results over all roots of $C_{2}$ with $|z|\le50$ for $30$ random parameter sets per model. Every photon cutoff retains all states with $\Nop\le3$. This suffices, because a block $(m,m')$ at order $k$ is reached only through blocks with indices at most $(k+|m-m'|)/2$, which is at most three for every block tested. At the parameters of Fig.~\ref{fig:roots}, $c_{2}$ and $c_{6}$ agree to machine precision between photon cutoffs three and six.

\begin{table*}[t]
\caption{\label{tab:checks}Tests at random parameters, $30$ parameter sets per model, all roots of $C_{2}$ with $|z|\le50$. Block purity is the largest absolute deviation of the leading blocks with $m,m'\le3$ from $\phi_{m}\phi_{m'}^{\dagger}$, divided by the largest entry of $\phi_{m}\phi_{m'}^{\dagger}$. The jump-formula column gives the largest relative deviation of Eq.~\eqref{eq:jump} from the Lindblad $\Pp_{2,0}^{(6)}$. Both columns are set by rounding in double precision. The last column is the smallest prefactor over the tested roots. Detunings, couplings, and loss rates are in units of $\kappa$. The bound of Eq.~\eqref{eq:bound} assumes a charge-one control, so no $K$ is given for two-photon exchange.}
\begin{ruledtabular}
\footnotesize
\begin{tabular}{lcp{6.4cm}cccc}
Model & $K$ & Control and parameter ranges & Roots & Block purity & Jump formula & $\min\Cf$\\
\hline
Two-level emitter & $1$ & $E(z\hat{\sigma}^{+}+\bar z\hat{\sigma}^{-})$, $\Delta_{c},\Delta_{a}\in[-3,3]$, $g\in[0.3,4]$, $\log_{10}\gamma\in[-2,0]$ & $60$ & $<10^{-13}$ & $<2\times10^{-13}$ & $0.15$ \\
Three-level ladder & $2$ & $E(z\hat{b}^{\dagger}+\bar z\hat{b})$, $\Delta_{c},\Delta_{a}\in[-3,3]$, $\eta\in[-6,-0.2]$, $g\in[0.3,4]$, $\log_{10}\gamma\in[-2,0]$ & $60$ & $<10^{-13}$ & $<3\times10^{-13}$ & $9.1\times10^{-3}$ \\
Coupled Kerr modes & $\infty$ & $E(z\hat{b}^{\dagger}+\bar z\hat{b})$, $\Delta_{c},\Delta_{a}\in[-3,3]$, $\log_{10}U\in[-2,0.5]$, $J\in[0.3,3]$, $\log_{10}\gamma\in[-1,0.3]$ & $60$ & $<10^{-13}$ & $<3\times10^{-8}$ & $0.60$ \\
Two-photon exchange & -- & $E^{2}(z\hat{\sigma}^{+}+\bar z\hat{\sigma}^{-})$, $\Delta_{c}\in[-2,2]$, $\Delta_{a}\in[-4,4]$, $\log_{10}g\in[-1,1]$, $\log_{10}\gamma\in[-1,0.3]$ & $30$ & $<10^{-14}$ & $<10^{-13}$ & $2.2\times10^{-4}$ \\
\end{tabular}
\end{ruledtabular}
\end{table*}

Block purity and the jump formula hold in all four models up to rounding errors. The largest Kerr deviations come from two ill-conditioned roots with $|z|>4$, at which $\Pp_{2,0}^{(6)}$ is of order $10^{-7}$ while the intermediate quantities that cancel to produce it are of order one. When every matrix element, including the factors $\sqrt{n}$ and the products $\hat{L}_{\mu}^{\dagger}\hat{L}_{\mu}$, is formed in $40$-digit arithmetic and the linear system is solved at that precision, every Kerr deviation above $2\times10^{-13}$ falls below $10^{-33}$, so the deviation comes from rounding in the assembly and solution of the linear system. At the random parameter sets of the two-level model, the three coefficients of Eq.~\eqref{eq:betas} also reproduce the Lindblad values at machine precision. All roots of $C_{2}$ and $C_{3}$ lie in their annuli of Eq.~\eqref{eq:cauchy}. The smallest prefactor is positive in every model, so every tested root has order one. For the two-level emitter, this is what Eq.~\eqref{eq:bound} requires. For the ladder and the Kerr modes, the bound allows a higher order, which none of the random draws reaches. At the $60$ roots of the two-level model, the jump-created term carries more than half of $c_{6}$ at $45$ roots, with median $72\%$ and smallest share $20\%$.

Pure dephasing, a jump operator $\hat{\sigma}^{+}\hat{\sigma}^{-}$ at rate $\gamma_{\phi}$, conserves $\Nop$ and does not satisfy the assumptions of Sec.~\ref{sec:model}. It adds $-\ii\gamma_{\phi}\hat{\sigma}^{+}\hat{\sigma}^{-}/2$ to $\hat{H}_{\rm eff}$, and its jump term vanishes on every block $(m,0)$ because $\hat{\sigma}^{+}\hat{\sigma}^{-}|0\rangle=0$. The block $(n,0)$ therefore stays pure, Eq.~\eqref{eq:main} holds, and Eq.~\eqref{eq:betas} holds with $\tilde\Delta_{a}=\Delta_{a}-\ii(\gamma+\gamma_{\phi})/2$, so $C_{2}$ keeps its two roots. At $\gamma_{\phi}=0.01\kappa$, the modulus of the operating point $z_{2}$ moves from $0.7700$ to $0.7679$. On the diagonal blocks, however, the dephasing jump does act. At order $E^{2}$, it turns the one-excitation block into a mixture of rank two, and the drive carries the incoherent part into the population of $|2,0\rangle$ at order $E^{4}$, where interference does not remove it. At $z_{2}$, $c_{4}=2\Pp_{2,0}^{(4)}$ is then nonzero, and $g^{(2)}(0)$ tends to $c_{4}/c_{2}^{2}=38.1\,\gamma_{\phi}/\kappa$ as $E\to0$, linear in $\gamma_{\phi}$ to within $2.1\%$ up to $\gamma_{\phi}=0.01\kappa$, where it equals $0.374$. At $\gamma_{\phi}=0.01\kappa$, the full steady state at $E=10^{-4}$ agrees with this limit to $3\times10^{-7}$ relative. At $z_{1}$, the same limit is $10.1\,\gamma_{\phi}/\kappa$, so the choice of root sets the sensitivity to dephasing. A nonzero correlation in the limit of vanishing drive under dephasing has been shown for microcavity polaritons~\cite{Casalengua2020}, and the effect of dephasing on the two-drive scheme has been evaluated for a quantum dot in a cavity~\cite{Tang2015}. Here it appears as a floor below which the drive law of Fig.~\ref{fig:law}(a) cannot continue.

These results fix what an experiment with one emitter must control. Errors in the drive ratio and pure dephasing set the floors given above. A thermal population raises $\Nop$, so it also lies outside the conditions of Eq.~\eqref{eq:bound}, and it limited the antibunching observed with coupled microwave resonators~\cite{Vaneph2018}. The detection must resolve the dip of Fig.~\ref{fig:law}(b), whose half width is $0.6/\kappa$. In the main example, $z_{1}$ is the better operating point. Its prefactor is smaller by a factor of $3.7$, its floors from drive errors and from dephasing are lower, and at the same cavity drive it gives $2.4$ times the photon number of $z_{2}$, at the cost of an emitter drive $1.7$ times stronger. Circuit quantum electrodynamics provides the elements of such an experiment. A transmon has its own drive line for single-qubit gates~\cite{Blais2021}, both tones can come from one microwave source, and the correlations of the emitted field have been measured with linear amplifiers for a transmon coupled to a resonator with $\kappa/2\pi\approx4$~MHz and $\gamma\approx0.1\kappa$~\cite{Lang2011}. With these loss rates, a coupling $g/2\pi=8$~MHz, smaller than the $73$~MHz of that device, and the detunings of the main example, the operating points are close to those of Fig.~\ref{fig:roots}. For a transmon anharmonicity of $250$~MHz, the second level moves them by about one percent and changes the prefactor by about two percent. The half width of the dip of $g^{(2)}(t)$ is then about $24$~ns, comparable to the time resolution of the $20$~MHz filter used in that measurement. That filter would average the correlation over the dip, and resolving it requires a detection bandwidth several times larger. For the dephasing floor at $z_{1}$ to stay below the drive-law value $\Cf\langle \hat{a}^{\dagger}\hat{a}\rangle$ at $\langle \hat{a}^{\dagger}\hat{a}\rangle=10^{-4}$, $\gamma_{\phi}\lesssim2\times10^{-4}\kappa$ is needed, that is, a pure-dephasing time $2/\gamma_{\phi}$ above about $400$~$\mu$s. This is a thousand times the emitter lifetime $1/\gamma\approx0.4$~$\mu$s, so the coherence of the emitter must be limited by its decay.

\section{The three-level ladder}\label{sec:ladder}

The three-level ladder has a charge-one control and jumps that each remove one excitation, and $K=2$, so the bound of Eq.~\eqref{eq:bound} allows order two.

A numerical minimization of $\Cf$ over the parameters, with $z$ at the root of $C_{2}$ that gives the smaller $\Cf$, does not find a zero of $c_{6}$ in any of the three charge-one models of Table~\ref{tab:checks}. It uses differential evolution from three seeds, followed by a local minimization, over $|\Delta_{c}|,|\Delta_{a}|\le3$, $|\eta|,|U|\le10$, $0.1\le g,J\le5$, and $0.1\le\gamma\le3$. The smallest values are $1.68\times10^{-4}$ for the two-level emitter, $1.42\times10^{-4}$ for the ladder, and $1.21\times10^{-4}$ for the Kerr modes. Every optimum lies on the edge of the range, at the largest cavity detuning and the smallest matter loss rate. These optima follow the fall of $\Cf$ at the emitter-like polariton resonance found in Sec.~\ref{sec:order}, cut off by the edge of the range, and none of them is a zero.

In the basis $|n,s\rangle$, with $s=0,1,2$ the excitation of $\hat{b}$, the raising part of the drive is $\hat{V}=\hat{a}^{\dagger}+z\hat{b}^{\dagger}$, and the blocks of $\hat{H}_{\rm eff}$ are
\begin{equation}
\begin{gathered}
\hat{H}_{1}=\begin{pmatrix}\tilde\Delta_{c}&g\\ g&\tilde\Delta_{a}\end{pmatrix} ,\\
\hat{H}_{2}=\begin{pmatrix}2\tilde\Delta_{c}&\sqrt{2}g&0\\ \sqrt{2}g&\tilde\Delta_{c}+\tilde\Delta_{a}&\sqrt{2}g\\ 0&\sqrt{2}g&2\tilde\Delta_{a}+\eta\end{pmatrix} ,\\
\hat{H}_{3}=\begin{pmatrix}3\tilde\Delta_{c}&\sqrt{3}g&0\\ \sqrt{3}g&2\tilde\Delta_{c}+\tilde\Delta_{a}&2g\\ 0&2g&\tilde\Delta_{c}+2\tilde\Delta_{a}+\eta\end{pmatrix} ,
\end{gathered}
\label{eq:Hladder}
\end{equation}
in the bases $\{|1,0\rangle,|0,1\rangle\}$, $\{|2,0\rangle,|1,1\rangle,|0,2\rangle\}$, and $\{|3,0\rangle,|2,1\rangle,|1,2\rangle\}$. Since $\hat{a}^{2}\phi_{3}=\sqrt{6}\langle3,0|\phi_{3}\rangle|1,0\rangle+\sqrt{2}\langle2,1|\phi_{3}\rangle|0,1\rangle$, the pure-state term vanishes when
\begin{equation}
\langle3,0|\phi_{3}\rangle=\langle2,1|\phi_{3}\rangle=0 ,
\label{eq:purezero}
\end{equation}
and only then. Over a common denominator, the numerator of $\langle2,1|\phi_{3}\rangle$ is a cubic in $z$ that factors as $(\tilde\Delta_{c}z-g)\,W(z)$, with $W$ quadratic. At $z=g/\tilde\Delta_{c}$, the $|0,1\rangle$ component of $\phi_{1}$ vanishes, $\phi_{1}=-|1,0\rangle/\tilde\Delta_{c}$, and $C_{2}=1/\tilde\Delta_{c}^{2}\neq0$ for every $\Delta_{a}$, $g$, and $\eta$, so this value of $z$ is not an operating point. Equation~\eqref{eq:purezero} can therefore hold at a root of $C_{2}$ only where $W=0$.

The resultant of $W$ and $C_{2}$ in $z$ is proportional to $g^{4}\tilde\Delta_{c}^{2}(\eta+2\tilde\Delta_{a}+2\tilde\Delta_{c})\det \hat{H}_{2}\,\Omega$, with $\hat{H}_{2}$ of Eq.~\eqref{eq:Hladder} and the quartic
\begin{align}
\Omega={}&\eta^{4}+2\tilde\Delta_{a}\eta^{3}+\big(4\tilde\Delta_{a}\tilde\Delta_{c}+5\tilde\Delta_{c}^{2}+4g^{2}\big)\eta^{2} \nonumber\\
&+2\big(4\tilde\Delta_{a}^{2}\tilde\Delta_{c}+7\tilde\Delta_{a}\tilde\Delta_{c}^{2}+3\tilde\Delta_{c}^{3}-4g^{2}\tilde\Delta_{a}-4g^{2}\tilde\Delta_{c}\big)\eta \nonumber\\
&-4\tilde\Delta_{c}\big(\tilde\Delta_{a}^{3}+2\tilde\Delta_{a}^{2}\tilde\Delta_{c}+\tilde\Delta_{a}\tilde\Delta_{c}^{2}\big)+4g^{2}\big(\tilde\Delta_{a}+\tilde\Delta_{c}\big)^{2} .
\label{eq:quartic}
\end{align}
Here $g\neq0$, $\tilde\Delta_{c}$ has imaginary part $-\kappa/2$, $\eta+2\tilde\Delta_{a}+2\tilde\Delta_{c}$ has imaginary part $-(\kappa+\gamma)$ for real $\eta$, and complete decay keeps $\det \hat{H}_{2}$ nonzero, so only $\Omega$ can vanish. Where $\Omega=0$, $\langle3,0|\phi_{3}\rangle$ also vanishes at the common root of $C_{2}$ and $W$, since its numerator there is divisible by $\Omega$, and Eq.~\eqref{eq:purezero} holds. A physical solution needs $\eta$ real. With $\kappa=1$, the parameters $\Delta_{c}$, $\Delta_{a}$, $g$, $\gamma$, and $\eta$ are five real numbers, and $\Omega=0$ imposes two real conditions, so the solutions form a three-parameter family of operating points. The family contains points with either sign of $\eta$, for instance $\eta=-1.862$ at $\Delta_{c}=-0.5$, $\Delta_{a}=0.2914$, $g=1$, and $\gamma=1$, where $\Cf=1.02$. At a generic point, the construction agrees with the numerical amplitudes to machine precision. One point of the family, at $\Delta_{c}=1$, $g=0.8$, and $\gamma=0.1$, is, to six digits,
\begin{equation}
\begin{gathered}
\Delta_{a}=-1.016261 ,\qquad \eta=1.615437 ,\\
z=0.089273-0.830169\ii .
\end{gathered}
\label{eq:point}
\end{equation}
At its full-precision values, and at every photon cutoff from three to six,
\begin{equation}
|C_{2}|<10^{-15} ,\qquad \Cf^{\rm pure}<10^{-28} ,\qquad \Cf=14.12 ,
\label{eq:pointvalues}
\end{equation}
and the whole of $\Cf$ comes from the jump-created term. At the six digits of Eq.~\eqref{eq:point}, $|C_{2}|=7\times10^{-7}$ and $\Cf^{\rm pure}=1.5\times10^{-11}$, both negligible against $\Cf$, which the rounding leaves unchanged to five digits.

On the family, the truncated pure state gives $c_{6}=0$ and so predicts order two. The order on the family then depends on the jump-created term alone. We take $g\neq0$ and $\kappa,\gamma>0$, label the matter emission by $\mu$, and call $T(t)=\langle2,0|e^{\hat{A}t}y_{\mu}\rangle$ the post-jump amplitude of this channel, with $\hat{A}$ and $y_{\mu}$ of Eq.~\eqref{eq:yA}. With all rates in units of $g$ instead of $\kappa$, so that $D_{1}=\tilde\Delta_{a}\tilde\Delta_{c}-1$, the common root of $C_{2}$ and $W$ is
\begin{equation}
\begin{split}
z^{*}={}&\tilde\Delta_{a}+\tilde\Delta_{c}\\
&-\frac{2\bigl[\eta+(\tilde\Delta_{a}+\tilde\Delta_{c})(\tilde\Delta_{a}\tilde\Delta_{c}+2\tilde\Delta_{c}^{2}-1)\bigr]}{\eta^{2}+(2\tilde\Delta_{a}+\tilde\Delta_{c})\eta+4\tilde\Delta_{c}(\tilde\Delta_{a}+\tilde\Delta_{c})} .
\end{split}
\label{eq:zstar}
\end{equation}
Over the common denominator $(\det\hat{H}_{1})^{2}\det\hat{H}_{2}\det\hat{H}_{3}$, the numerators of $T(0)$, $\dot T(0)$, and $\ddot T(0)$ are cubic polynomials in $z$. We insert Eq.~\eqref{eq:zstar}, clear the cube of its denominator, and reduce modulo $\Omega$. The numerators of $T(0)$ and $\dot T(0)$ then vanish, so $T(0)=\dot T(0)=0$ on the whole family, and $T\not\equiv0$ wherever $\ddot T(0)\neq0$. The numerator of $\ddot T(0)$ becomes a cubic in $\eta$ whose coefficients share the factor $D_{1}$. With this factor removed, its resultant with $\Omega$ in $\eta$ is, up to a constant,
\begin{equation}
D_{1}^{6}(\tilde\Delta_{a}+2\tilde\Delta_{c})^{8}(\tilde\Delta_{a}+\tilde\Delta_{c})^{10}F_{1}F_{2}^{6} ,
\label{eq:Tfactors}
\end{equation}
with
\begin{align}
F_{1}&=\tilde\Delta_{a}\tilde\Delta_{c}+2\tilde\Delta_{c}^{2}+3 ,\nonumber\\
F_{2}&=\tilde\Delta_{a}^{2}\tilde\Delta_{c}^{2}+3\tilde\Delta_{a}\tilde\Delta_{c}^{3}-4\tilde\Delta_{a}\tilde\Delta_{c}+2\tilde\Delta_{c}^{4}-3\tilde\Delta_{c}^{2}+3 .
\label{eq:Fdefs}
\end{align}
Complete decay keeps $D_{1}$ nonzero, and the imaginary parts of $\tilde\Delta_{a}+2\tilde\Delta_{c}$ and $\tilde\Delta_{a}+\tilde\Delta_{c}$ are $-(\kappa+\gamma/2)$ and $-(\kappa+\gamma)/2$, so only $F_{1}$ or $F_{2}$ can vanish. On $F_{1}=0$, $\Omega$ and the cubic share the root $\eta=2\tilde\Delta_{c}+6/\tilde\Delta_{c}$, at which $\det\hat{H}_{3}=0$. On $F_{2}=0$, they share $\eta=-2\tilde\Delta_{c}-3\tilde\Delta_{a}+3/\tilde\Delta_{c}$, at which $\det\hat{H}_{2}=\det\hat{H}_{3}=0$. Complete decay excludes both. Counted with multiplicity, a second common root occurs only at $\tilde\Delta_{c}^{2}=-2$ and $-3$ on $F_{1}=0$ and at $\tilde\Delta_{c}^{2}=-3$ and $-3/5$ on $F_{2}=0$. The two points with $\tilde\Delta_{c}^{2}=-3$ lie on both curves, and at each of the six points the imaginary parts of $\tilde\Delta_{c}$ and $\tilde\Delta_{a}$ have opposite signs. The resultant of the denominator of Eq.~\eqref{eq:zstar} with $\Omega$ is proportional to $(\tilde\Delta_{a}+\tilde\Delta_{c})^{2}(\tilde\Delta_{a}+2\tilde\Delta_{c})^{2}F_{2}$, and on $F_{2}=0$ the two share only the root at which $\det\hat{H}_{2}=0$. Equation~\eqref{eq:zstar} and the divisibility used above therefore hold at every physical point of the family. The factorizations and eliminations of this section are done by computer algebra.

Hence $\ddot T(0)\neq0$ at every operating point of the family, $T\not\equiv0$, $\Pp_{2,0}^{(6)}\ge\gamma\int_{0}^{\infty}|T|^{2}\dd t>0$, and $c_{6}>0$. Off the family, $\hat{a}^{2}\phi_{3}\neq0$ at every root of $C_{2}$, so $c_{6}\ge\|\hat{a}^{2}\phi_{3}\|^{2}>0$. The ladder has no operating point of order two, although its excitation capacity allows one. At $401$ points of the family with $|\Delta_{c}|\le6g$, $10^{-1.5}\le\kappa/g\le10$, and $10^{-2}\le\gamma/g\le10$, we divide $T(0)$, $\dot T(0)$, and $\ddot T(0)$ by $\|y_{\mu}\|$, $\|\hat{A}\|\|y_{\mu}\|$, and $\|\hat{A}\|^{2}\|y_{\mu}\|$. The normalized $|T(0)|$ and $|\dot T(0)|$ are below $10^{-12}$, the normalized $|\ddot T(0)|$ is at least $3.3\times10^{-4}$, and $\Cf$ is at least $0.09$.

\begin{figure}[t]
\includegraphics[width=\columnwidth]{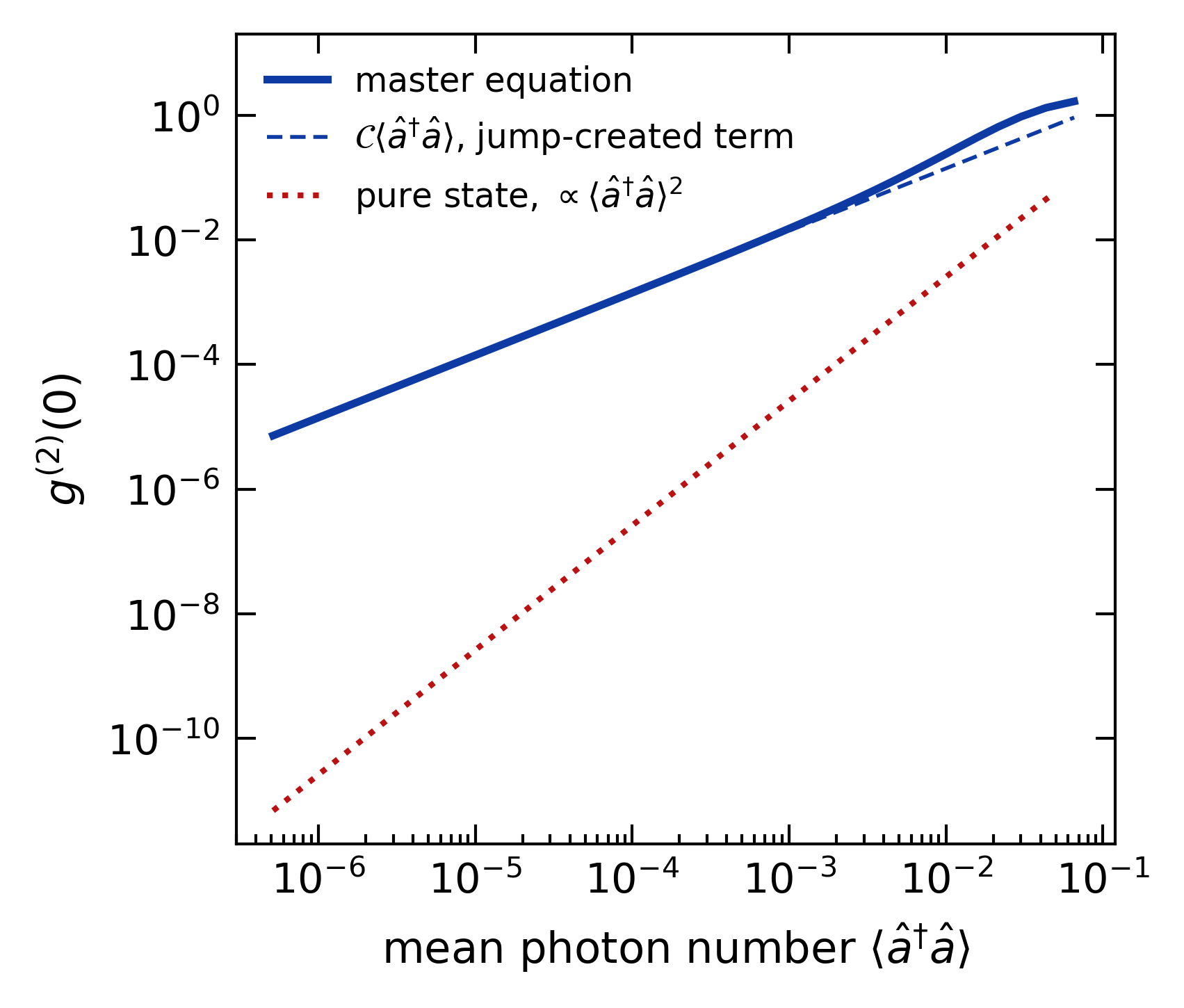}
\caption{\label{fig:ladder}$g^{(2)}(0)$ against $\langle \hat{a}^{\dagger}\hat{a}\rangle$, on logarithmic axes, for the three-level ladder at the operating point of Eq.~\eqref{eq:point}, at which the truncated pure state predicts order two, with $\Delta_{c}=1$, $g=0.8$, $\kappa=1$, and $\gamma=0.1$. The solid line is the full master equation. The dashed line is $\Cf\langle \hat{a}^{\dagger}\hat{a}\rangle$ with $\Cf=14.12$ from Eqs.~\eqref{eq:c6} and~\eqref{eq:jump}. The dotted line, which falls as $\langle \hat{a}^{\dagger}\hat{a}\rangle^{2}$, is $g^{(2)}(0)$ of the truncated pure state from the non-Hermitian amplitude equations.}
\end{figure}

Figure~\ref{fig:ladder} compares the master equation with the truncated pure state at the point of Eq.~\eqref{eq:point}. The truncated pure state cancels the two-photon amplitude at leading order and every component of $\phi_{3}$ with two or more photons, and its correlation falls as the square of the photon number. The correlation from the master equation falls with slope one. After each emission, the post-jump state relaxes back through a nonzero two-photon amplitude, and the resulting two-photon population sets the whole residual. At the smallest drive, $g^{(2)}(0)/\langle \hat{a}^{\dagger}\hat{a}\rangle$ agrees with $\Cf=14.12$ to $4\times10^{-5}$ relative, and the deviation grows in proportion to $\langle \hat{a}^{\dagger}\hat{a}\rangle$, as the next order of the expansion requires. Below $E=0.017$, the master equation is solved in $45$-digit arithmetic at photon cutoff four, and cutoff five changes the result by less than $3\times10^{-12}$ relative. Above $E=0.017$, it is solved in double precision at cutoff seven. The pure-state curve comes from the non-Hermitian amplitude equations at photon cutoff seven and gives $g^{(2)}(0)/\langle \hat{a}^{\dagger}\hat{a}\rangle^{2}\to26.21$ at weak drive. Keeping only the leading amplitudes $\phi_{m}$ gives $\|\hat{a}^{2}\phi_{4}\|^{2}/c_{2}^{4}=22.19$ instead, because the amplitude equations add a correction of order $E^{4}$ to the two-excitation amplitude, whose $|2,0\rangle$ component contributes the remaining $4.02$. Both are of order two. At $\langle \hat{a}^{\dagger}\hat{a}\rangle=10^{-4}$, the two curves of Fig.~\ref{fig:ladder} differ by a factor of about $5\times10^{3}$, and this factor grows as the drive is reduced.

\section{Comparison with earlier treatments}\label{sec:related}

The two-photon-exchange case of Fig.~\ref{fig:mech}(b) is the universal photon blockade of Ref.~\cite{Zhou2025} and the one-emitter case of its collective extension in Ref.~\cite{Chang2026}, whose Eq.~(A21) estimates $g^{(2)}(0)$ from the three-photon amplitude of a truncated pure state, while its numerical results come from the full master equation. In the present notation, that estimate is $\|\hat{a}^{2}\phi_{3}\|^{2}E^{2}/c_{2}^{2}$, whose coefficient of $E^{2}$ is the pure-state column of Table~\ref{tab:dense}. It has the correct order in the drive, as Eq.~\eqref{eq:c6} requires, and misses the jump-created term. At $g/\kappa=0.2$ and $6$, two couplings used in that work, the exact value exceeds it by factors of $1.908$ and $1.338$ for one emitter.

Equation~\eqref{eq:bound} explains the linear law found for a cavity with an undriven emitter at the optimal condition~\cite{Flayac2017}, because there the cavity alone is driven, every loss removes one excitation, and a two-level emitter holds one excitation. Equation~\eqref{eq:c6} separates the two causes proposed for coupled Kerr modes in the same work, states beyond the truncation and mixedness. States beyond the two-excitation truncation give the pure-state term $\|\hat{a}^{2}\phi_{3}\|^{2}$, and the mixedness created by the jumps gives $2\Pp_{2,0}^{(6)}$. At the optimal condition of that work, with $g=\kappa/\sqrt{2}$, $\gamma=\kappa$, zero detunings, and $z=0$, the exact prefactor is $\Cf=66.2$, and the jump-created term carries $71\%$ of $c_{6}$.

Block purity confirms, for the leading blocks, the argument used to drop the jump terms for the present model at equal detunings~\cite{Zhao2026} and for a Kerr dimer~\cite{Ohadi2026}, because no jump reaches a leading block. At an operating point, however, the leading two-photon amplitude cancels, and the block below it, fed by the jumps, enters at the same order as the three-excitation leading block. The truncated pure state is thus exact for every quantity carried by a leading block and omits the jump-created population whenever the leading two-photon amplitude cancels. Equation~\eqref{eq:jump} gives the population of $|2,0\rangle$ that the jumps create, for any matter with complete decay at an interference operating point. For a giant atom coupled to several cavities, the deviation of the truncated state from the master equation has been attributed to neglected multiphoton contributions~\cite{Cui2026}.

For two coupled bosonic modes, $K$ is unbounded, and the bound of Eq.~\eqref{eq:bound} gives no constraint, although the order is one at every Kerr operating point of Table~\ref{tab:checks}. For weak nonlinearity, the blockade is a form of optimized Gaussian squeezing~\cite{Lemonde2014}, and the optimal displaced squeezed state gives $g^{(2)}(0)\simeq4\langle \hat{a}^{\dagger}\hat{a}\rangle$ at low occupation~\cite{Flayac2017}, which is order one. The tested Kerr points reach $\Cf=0.60$, below this value, and so lie outside the Gaussian regime. Under the conditions of Eq.~\eqref{eq:bound}, the capacity $K\ge p$ is necessary for order $p$ but, as the ladder shows, not sufficient.

\section{Conclusion}\label{sec:conclusion}

For a cavity coupled to a general matter system, the highest excitation blocks at each order of the weak-drive expansion form a pure state. This pure state is the part of the weak-excitation description, and of the truncated-amplitude method, that is exact. The amplitude for emitting a given number of photons is a polynomial in the complex ratio of the two drives when the control enters at the order that matches its charge. The number of operating points of interference blockade is therefore known. They lie in an annulus fixed by a few evaluations, and the standard cancellation condition follows as a special case.

When the matter drive adds one excitation and every loss removes one, the order of the blockade cannot exceed the number of excitations the matter can hold, whatever the detunings, couplings, loss rates, and drive ratio. At an operating point, a single two-level emitter gives a pair correlation that falls in proportion to the photon number, so that a weaker drive lowers the pair correlation and the brightness in the same proportion. The prefactor of this law contains a two-photon population created during the relaxation that follows each quantum jump. This population lies outside every truncated pure state, and it carries most of the residual correlation at most of the tested operating points of a cavity with one emitter. A design value of the correlation taken from amplitude equations must therefore be raised by the factor derived here. After each emission, the emitter and the drive feed the cavity with opposite amplitudes, so the antibunching persists for a time set by the polaritons. At weak drive, its dependence on the delay is the same at both operating points. Drive errors and pure dephasing add further floors in an experiment, and a thermal population lies outside the conditions of the bound. The detection must resolve the antibunching dip. In an anharmonic three-level ladder, the truncated pure state predicts a faster blockade on a family of operating points, and the jump-created population keeps the first-order law there. Both the bound and the jump-created term follow from the structure of the master equation alone, so they hold for any matter system whose Hamiltonian conserves the excitation number and whose excited states all decay. The bound further requires a driven cavity, a matter drive that adds one excitation, and losses that each remove one.

\begin{acknowledgments}
This work was supported in part by the National Key Research and Development Program of China under Contract No.~2025YFA1613900 and by the National Natural Science Foundation of China (NSFC) under Grants No.~12475087 and No.~12235008. During the preparation of this work the authors used Claude Opus 5.5 and Claude Fable 5.2 (Anthropic) in order to check the code and the language of the manuscript. After using these tools, the authors reviewed and edited the content as needed and take full responsibility for the content of the published article.
\end{acknowledgments}

\section*{Data availability}
The data that support the findings of this article are not currently publicly available. The code and data are provided to the editors and referees with the submission and will be deposited in a public repository upon acceptance.

\end{document}